\documentclass[aps,pre,reprint, superscriptaddress]{revtex4-2}

\usepackage{graphicx}% Include figure files
\usepackage{amsmath}
\usepackage{mathptmx}
\usepackage{enumitem}
\usepackage{xcolor}

\usepackage[colorlinks=true, 
linkcolor=blue,
citecolor=red, 
urlcolor=blue, 
hypertexnames=true]
{hyperref}

\begin{document}

\title{Nonequilibrium stationary state of a stochastically
driven interacting gas in a harmonic trap
}

\author{Nikhil Mesquita}
\affiliation{Raman Research Institute, Bangalore 560080, India}

\author{Manas Kulkarni}
\affiliation{International Centre for Theoretical Sciences, TIFR,
Bangalore 560089, India}

\author{Satya N. Majumdar}
\affiliation{LPTMS, CNRS, Universit\'e Paris-Sud, Universit\'e Paris-Saclay, 91405 Orsay, France}

\author{Sanjib Sabhapandit}
\email{sanjib@rri.res.in}
\affiliation{Raman Research Institute, Bangalore 560080, India}

\date{\today}

\begin{abstract}
We consider a harmonically confined gas of $N$ particles in thermal
equilibrium where the particles interact pairwise with the interaction potential
depending only on their separation. We then drive the system out of equilibrium by
shaking the center of the harmonic trap using an arbitrary stochastic protocol. We show that the system eventually reaches a nonequilibrium steady state (NESS), where the joint probability density function of the positions of the particles has a special conditional-equilibrium form, which can be fully expressed in terms of the equilibrium Gibbs-Boltzmann distribution of the gas in a static harmonic trap centered at an auxiliary position $u$, averaged over the stationary distribution of $u$, whose dynamics is determined by that of the trap center. We illustrate this for the one-dimensional Riesz gas, with repulsive interactions $\propto|x_i-x_j|^{-k}$, when the trap center is driven by white noise or dichotomous noise, and show that the steady-state density profile exhibits interesting shape transitions arising from the interplay between the repulsive pair interactions and the stochastic driving of the trap center. 
\end{abstract}

\maketitle

\section{Introduction}

The stationary state of a confined $d$-dimensional interacting many-particle system in contact with a heat bath is an equilibrium one, where the joint probability density function (JPDF)  $P_\text{eq}(\mathbf{x}_1, \mathbf{x}_2, \dotsc, \mathbf{x}_N)$ of the positions of the particles is a priori given by the Gibbs-Boltzmann distribution, 
\begin{equation}
\label{eq:Gibbs}
    P_\text{eq}(\{ \mathbf{x}_j\}) = \frac{1}{Z} e^{- \beta E(\{ \mathbf{x}_j\})} \, .
\end{equation}
Here, $\beta=1/(k_\text{B} T)$ is the inverse temperature, $E(\{ \mathbf{x}_j\})$ denotes the energy of a configuration, and $Z$ is the normalizing partition function such that
\begin{equation}
    \int_{-\infty}^\infty\cdots \int_{-\infty}^\infty  P_\text{eq}(\{ \mathbf{x}_j\})\, d\mathbf{x}_1 \cdots  d\mathbf{x}_N  =1\, .
    \label{eq:Pnorm1}
\end{equation}
When such a system is driven out of equilibrium by, e.g., an external stationary stochastic force, the system reaches a nonequilibrium steady state (NESS) with nonzero probability currents in the configuration space. However, determining precisely the position distribution in the NESS is, in general, far from trivial, as there is no standard principle like in equilibrium. In particular, finding the position distribution explicitly is, generically, even harder when the particles are interacting. 

\begin{figure}
    \centering
    \includegraphics[width=\columnwidth]{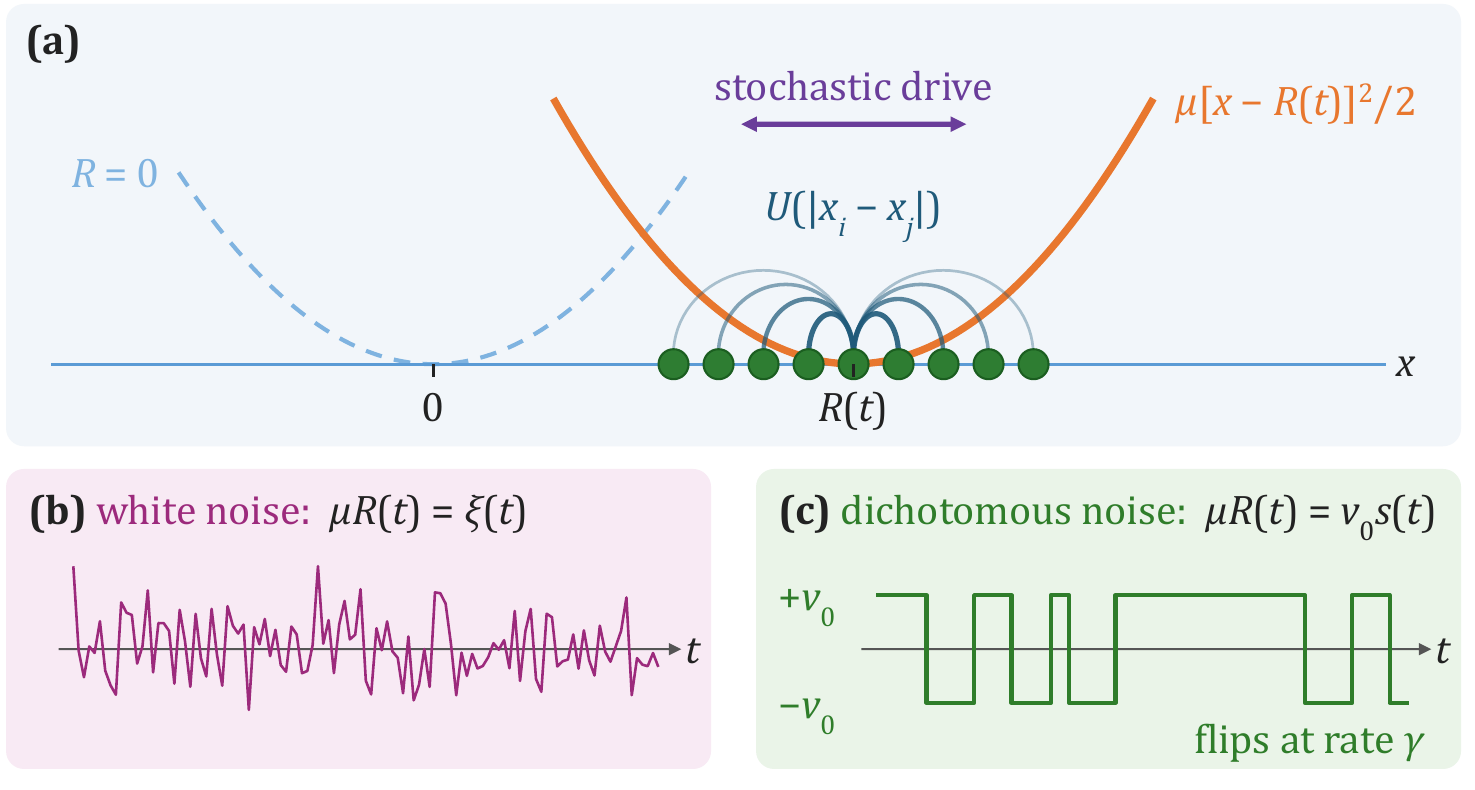}
    \caption{Schematic of the setup, shown in one dimension.
    (a) $N$ particles with positions $x_j$, interacting via a pairwise potential
    $U(|x_i-x_j|)$, are confined in a harmonic trap of stiffness $\mu$ [Eq.~\eqref{eq:energy}]
    and evolve by the overdamped Langevin dynamics in Eq.~\eqref{eq:langevin}, in contact with
    a heat bath at temperature $T$. The arcs indicate the interactions of one particle with
    all the others. The center $R(t)$ of the trap (orange solid curve) is driven by an external
    stochastic protocol, indicated by the double arrow. The dashed blue curve shows the undriven
    trap, $R=0$, in which the gas relaxes to the equilibrium state in Eq.~\eqref{eq:Gibbs}.
    (b) Driving by Gaussian white noise, $\mu R(t)=\xi(t)$ with
    $\langle\xi(t)\xi(t')\rangle=2\sigma^2\delta(t-t')$ [Eq.~\eqref{eq:R-white}], for which the
    auxiliary variable $u(t)$ in Eq.~\eqref{eq:Langevin-u} is an Ornstein-Uhlenbeck process with
    the Gaussian stationary distribution in Eq.~\eqref{eq:hu1}.
    (c) Driving by dichotomous noise, $\mu R(t)=v_0\,s(t)$ [Eq.~\eqref{eq:R-dichotomous}], where
    $s(t)=\pm1$ flips at a constant rate $\gamma$. In this case $u(t)$ is the position of a
    harmonically confined run-and-tumble particle, with the stationary distribution in
    Eq.~\eqref{eq:hu2} supported on $(-l_0,l_0)$.
    For any drive for which $u(t)$ reaches a stationary state, the stationary state of the gas
    is given by Eq.~\eqref{eq:Ceq}. The time traces in (b) and (c) are illustrative samples.}
    \label{fig:setup}
\end{figure}

In this paper, we show how to construct explicitly the position distribution in the NESS for interacting systems with arbitrary pairwise interactions. The form of the interactions  depend only on the separations between particles and the system is confined in a $d$-dimensional harmonic trap (which can be anisotropic).  The center of the trap $\mathbf{R}(t)$ is externally driven by an arbitrary  stationary stochastic protocol [Fig.~\ref{fig:setup}]. More precisely, we consider a system where the energy as a function of the positions at any instant $t$ is given by
\begin{align}
\label{eq:energy}
    E(\{ \mathbf{x}_j\}, t) = \frac{1}{2} \sum_{i=1}^N \sum_{n=1}^d  \, \mu_n \bigl[x_{i,n} - R_{n}(t)\bigr]^2 + \frac{1}{2}\sum_{i \neq j} \, U(|\mathbf{x}_{i} -\mathbf{x}_{j}|) \, ,
\end{align}
where $i$ refers to the index of the particle and $x_{i,n}$ with $n=1, 2, \dotsc, d$ denotes the $n$-th component of the position vector $\mathbf{x}_i$ of the $i$-th particle. The trap can be generically anisotropic with 
$\mu_n$ denoting the stiffness of the trap in the $n$-th direction and $R_{n}(t)$ is the $n$-th component of the trap center $\mathbf{R}(t)$. The energy function $E(\{ \mathbf{x}_j\})$ in the equilibrium distribution in Eq.~\eqref{eq:Gibbs} corresponds to setting  $\mathbf{R}(t)=0$ in Eq.~\eqref{eq:energy}. The positions of the particles evolve by the overdamped Langevin equation 
\begin{equation}
\label{eq:langevin}
    \frac{d x_{j,n}}{dt}  = -\mu_n \bigl[x_{j,n}-R_{n}(t)\bigr] +  \sum_{i \neq j}^{N} F_{j,n}(|\mathbf{x}_{i} -\mathbf{x}_{j}|)  +  \eta_{j,n}(t) \, ,  
\end{equation}
where 
\begin{math}
    F_{j,n} (|\mathbf{x}_{i} -\mathbf{x}_{j}|) = -{\partial U (|\mathbf{x}_{i} -\mathbf{x}_{j}|)}/{\partial x_{j,n}}
\end{math}
is the force exerted on the $j$-th by the $i$-th particle along the $n$-th direction. The Gaussian white noises $\{\eta_{i,n} {(t)} \}$ are uncorrelated in time, and independent for each particle and along each direction, i.e., 
\begin{equation}
    \langle \eta_{i,n}{(t)}\eta_{j,n'}{(t')}\rangle =  2 k_\text{B} T\delta_{i,j}\, \delta_{n,n'}\, \delta (t-t') \, .
\end{equation}
The trap center $\mathbf{R}(t)$ undergoes an independent stochastic dynamics whose details depend on the specific protocol of the external driving. To state our main result, let us first define an auxiliary $d$-dimensional vector $\mathbf{u}(t)\equiv \{u_1(t), u_2 (t), \dotsc, u_d(t)\}$ that evolves by the Langevin equation 
\begin{equation}
\label{eq:lange_u} 
    \frac{du_n}{dt} = -\mu_n u_n(t) + \mu_n R_{n}(t)\, . 
\end{equation}

We assume that the driving protocol $\mathbf{R}(t)$
is a stationary stochastic process such that the Fokker-Planck equation associated  with Eq.~\eqref{eq:lange_u} has a stationary solution given by the probability density function  (PDF) $h(\mathbf{u})$, which is normalized to unity, i.e., $\int _{-\infty}^{\infty} \, d\mathbf{u}\, \, h(\mathbf{u})=1$. One of our main results in this paper is to show the JPDF of positions of the particles at long times  converges to a stationary form given explicitly by 
\begin{equation}
\label{eq:Ceq}
    P_\text{st}(\{\mathbf{x}_j\}) = \int _{-\infty}^{\infty} \, d\mathbf{u}\, \, h(\mathbf{u}) \, P_\text{eq} (\{\mathbf{x}_j-\mathbf{u}\}) \, ,
\end{equation}
where $P_\text{eq}(\{\mathbf{x}_i-\mathbf{u}\})$ is given by
\begin{eqnarray}
P_\text{eq}(\{\mathbf{x}_i-\mathbf{u}\})&=&\frac{1}{Z}\exp\Bigg\{-\frac{\beta}{2}\Bigg[\sum_{i=1}^N\sum_{n=1}^d\mu_n\,(x_{i,n}-u_n)^2\nonumber\\
&&+\sum_{i\neq j}U\big(|\mathbf{x}_i-\mathbf{x}_j|\big)\Bigg]\Bigg\} \,,
\label{eq:pvx}
\end{eqnarray} 
with Z normalizing this distribution as in Eq.~\eqref{eq:Pnorm1}.
Several comments are in order: (i) Since 
the equilibrium distribution $P_\text{eq}{(\{ \mathbf{x}_j\})}$ is normalized [Eq.~\eqref{eq:Pnorm1}] and $\int _{-\infty}^{\infty} \, d\mathbf{u}\, \, h(\mathbf{u})=1$, the stationary distribution $P_\text{st}{(\{ \mathbf{x}_j\})}$ in Eq.~\eqref{eq:Ceq} is also normalized. (ii) The stationary state in Eq.~\eqref{eq:Ceq} is generically not an equilibrium state. (iii) This NESS in Eq.~\eqref{eq:Ceq} is in a \emph{conditional equilibrium} form in the following sense. Conditioned on $\mathbf{u}$, the $\{\mathbf{x}_j\}$ coordinates achieve the equilibrium state $P_\text{eq} (\{\mathbf{x}_j-\mathbf{u}\})$ in Eq.~\eqref{eq:pvx}, but then one needs to average over $\mathbf{u}$ drawn from $h(\mathbf{u})$. (iv) Equation~\eqref{eq:Ceq} holds no matter what the pairwise interaction potential $U{(\mathbf{r})}$ in Eq.~\eqref{eq:energy} is and for arbitrary driving protocol $\mathbf{R}(t)$ as long as the stationary PDF $h(\mathbf{u})$ associated with Eq.~\eqref{eq:lange_u} exists. Finally, Eq.~\eqref{eq:Ceq} generalizes the one-dimensional noninteracting case $U{(\mathbf{r})}=0$, studied in Ref.~\cite{SM2024}. 
 
The conditional equilibrium structure of the NESS JPDF in Eq.~\eqref{eq:Ceq} is analogous to the conditionally independent and identically distributed JPDF observed in several noninteracting systems driven by a fluctuating environment (see Ref.~\cite{MS2026} for a perspective article). The environmental fluctuations in such systems drive strong correlations into the system~\cite{BLM2023, BLM2024}. These correlations  have been termed dynamically emergent correlations (DEC) due to their dynamical origin. Most studies of DEC have focused on noninteracting systems~~\cite{BLM2023, BLM2024, SM2024, BKM2024, MMS2025, KMS2025}, which are typically driven to a NESS via stochastic resetting~\cite{KMS2025, dMS2026}. In contrast, the present study considers an interacting system, a setting that remains relatively unexplored~\cite{BMS2025, AMP2026, MKM2026}. Here, a conditionally equilibrium steady state emerges through the intricate interplay between the thermal white noise, 
and the stochastic driving of the center.

The JPDF in Eq.~\eqref{eq:Ceq} is the central object, from which all observables can be obtained. For example, the average density profile $\rho_\text{st}(\mathbf{x})$ [normalized to unity] of the gas in the NESS can be obtained by averaging
\begin{equation}
    \rho_\text{st}(\mathbf{x}) =\left \langle \frac{1}{N} \sum_{i=1}^N \delta(\mathbf{x}-\mathbf{x}_i)\right\rangle
    \label{eq:rho-st}
\end{equation}
with respect to the JPDF $P_\text{st}(\{\mathbf{x}_j\})$ in Eq.~\eqref{eq:Ceq}. Using the fact that the JPDF is permutationally invariant, it follows that the average density profile (normalized to unity) is identical to the marginal PDF of a single particle,
\begin{equation}
    \rho_\text{st}(\mathbf{x})=  \int _{-\infty}^{\infty} \, d\mathbf{u}\, \, h(\mathbf{u}) \, \rho_\text{eq} (\mathbf{x}-\mathbf{u}), 
    \label{eq:density-NESS}
\end{equation}
where 
\begin{equation}
    \rho_\text{eq} (\mathbf{x}) = \int_{-\infty}^\infty d\mathbf{x}_2\cdots \int_{-\infty}^\infty d\mathbf{x}_N \, P_\text{eq}(\{ \mathbf{x}_j\})
 \label{eq:density-eq}   
\end{equation}
is the equilibrium density profile of the gas in the absence of the driving of the trap center, i.e., $\mathbf{R}{(t)}=0$ in Eq.~\eqref{eq:langevin}. In Eq.~\eqref{eq:density-eq}, $P_\text{eq}(\{ \mathbf{x}_j\})$ is given by Eq.~\eqref{eq:Gibbs} with the energy function given in Eq.~\eqref{eq:energy} with $R_n(t)=0$. Similarly, one can also compute other interesting observables in terms of their equilibrium counterpart, as in Eq.~\eqref{eq:density-NESS}. However,  while the steps for computing the observables in equilibrium starting from the JPDF are clear, obtaining an explicit form is often very difficult. For example, the equilibrium density profile $\rho_\text{eq}(\mathbf{x})$ requires performing the multidimensional integral in Eq.~\eqref{eq:density-eq}, which is generically challenging. Nevertheless, there is a class of pairwise repulsive interaction potential $U(r)= J \,\text{sgn}(k) r^{-k}$ with $k>-2$ known as the Riesz gas~\cite{Riesz1938}, and its variants, where several observables in a harmonic trap [$\mathbf{R}(t)=0$ in Eq.~\eqref{eq:energy}] in equilibrium can be explicitly computed~\cite{Serfaty2024,ADK2019}. 
Hence, for such cases, it is also possible to compute the stationary density profile $\rho_\text{st}(\mathbf{x})$ in Eq.~\eqref{eq:density-NESS} upon computing $h(\mathbf{u})$ explicitly, as shown in the rest of this paper. 

Even though our model is general and our formalism is valid in all dimensions, for simplicity, we present in this paper, explicit results only in one dimension. 
However, even the one-dimensional results have direct relevance in ion trap experiments where both the harmonic trapping potential and the pairwise interactions are ubiquitous~\cite{ESG2000, SLW2018, AAD2026}.
By tuning the anisotropy of the harmonic trap, one can effectively tune the dimension of the gas and make it one-dimensional~\cite{MBD2026, CBM2013, ZPH2017}.
In particular, the Coulomb interaction between the ions corresponds to the  $k=1$ Riesz gas, which has been realized experimentally for cigar-shaped ion traps in three dimensions, which effectively behaves as a one-dimensional system~\cite{raizen1992,MBD2026, KCP2017, MF2004}. Similarly, the $k=3$ case of the Riesz gas has been realized in dipolar gases in one dimension~\cite{tang2018, kao2021}. Moreover, many theoretically prominent systems fall within the one-dimensional Riesz family of gases. These include the
 celebrated Dyson log gas~\cite{Dyson1962} ($k \to 0$, with $J = 1/|k|$), which has been extensively studied in the context of random matrix theory~\cite{Forrester2010},
the one dimensional one-component plasma ($k=-1$), also called the one-dimensional jellium model~\cite{ Lenard1961,Prager1962, Baxter1963}, and the Calogero-Moser model ($k=2$) which is encountered in various fields~\cite{Calogero1969, Calogero1971, Alexios2006,KP2017}. 
Riesz gases have been widely investigated from both physical~\cite{ADK2019,KKK2020,  BHK2021, KKK2021, SKA2022, KKK2022, Beenakker2023,DKM2023, KKK204,lpd1,lpd2,KS2026RG} as well as mathematical~\cite{Lewin2022, Hardin2018, LS2017} perspectives.

\begin{figure}[t]
    \centering
    \includegraphics[width=\columnwidth]{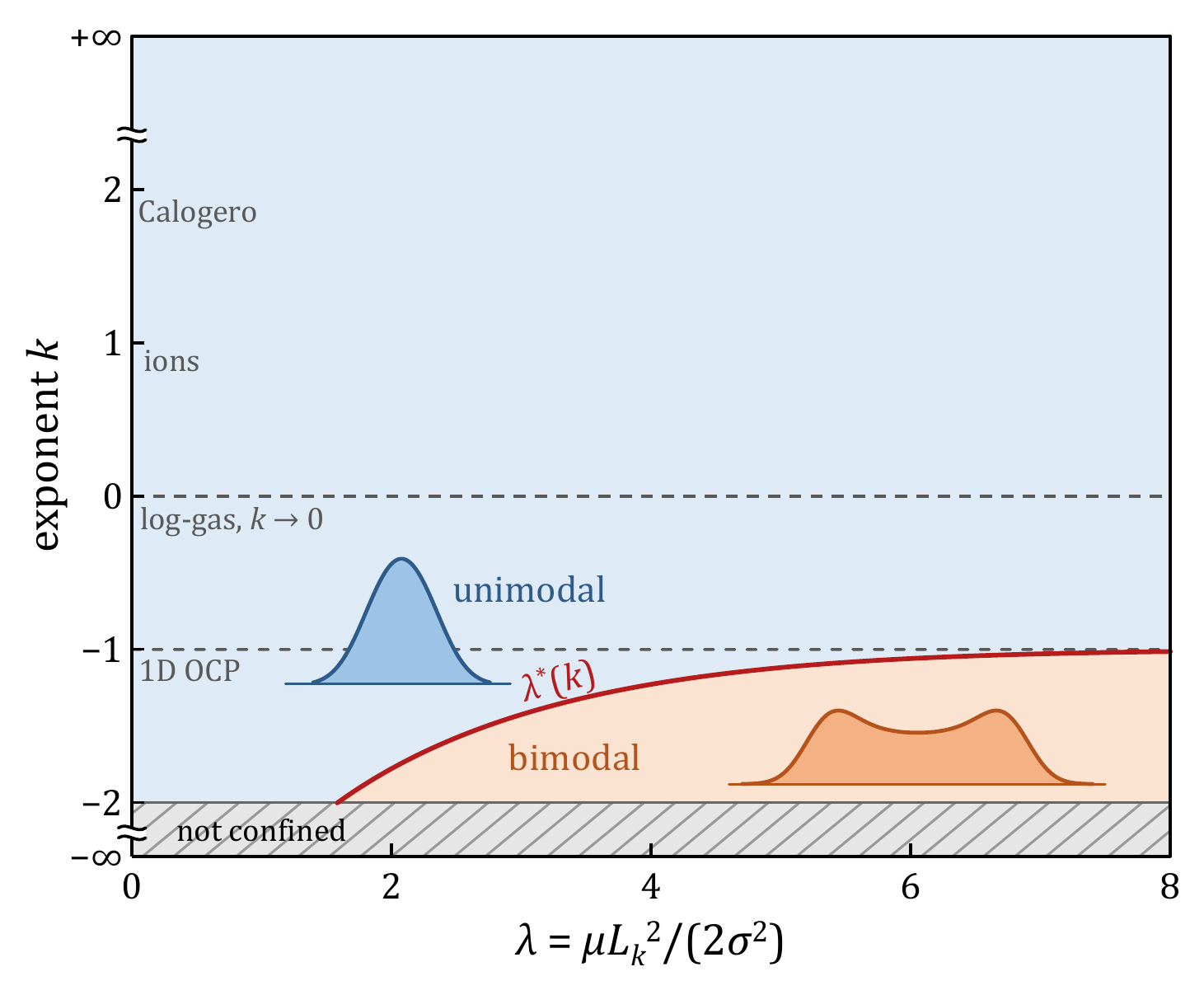}
    \caption{Phase diagram of the shape of the stationary density profile
    $\rho_\text{st}(x)$ of a one-dimensional Riesz gas in a harmonic trap whose center is
    driven by Gaussian white noise [Eqs.~\eqref{eq:R-white} and \eqref{eq:hu1}], in the
    plane of the dimensionless parameter $\lambda=\mu L_k^2/(2\sigma^2)$ and the Riesz
    exponent $k$. 
    In the blue region the density is unimodal, with a single maximum at the origin
    [$\rho_\text{st}''(0)<0$]. In the peach region it is bimodal, with a local minimum at
    the origin accompanied by two symmetric maxima [$\rho_\text{st}''(0)>0$]. 
    For $-2<k<-1$, i.e., $-\tfrac12<\gamma_k<0$, the profile changes from unimodal to
    bimodal across the critical line $\lambda^*(k)$ (red). This line is obtained by
    solving Eq.~\eqref{eq:lambda-star} numerically with $\gamma_k=(k+1)/2$, and its
    uniqueness follows from Eqs.~\eqref{eq:rst''-kummer} and \eqref{eq:1F1-series}.
    The critical line starts at $\lambda^*\simeq1.580$ as $k\to-2^+$, where
    Eq.~\eqref{eq:lambda-star} reduces to ${}_1F_1(-\tfrac12;1;\lambda^*)=0$. It diverges
    as $k\to-1^-$, approaching the line $k=-1$ from below.
    Insets: representative profiles in the regime $-2<k<-1$. 
    The dashed horizontal lines mark the log-gas ($k\to0$) and the one-dimensional
    one-component plasma ($k=-1$). The Calogero-Moser gas ($k=2$) and trapped ions with
    Coulomb repulsion ($k=1$) are also indicated. In the hatched region, $k\leq-2$, the
    gas is not confined by the harmonic trap.}
    \label{fig:phase}
\end{figure}

The paper is organized as follows. In Sec.~\ref{sec:general}, we introduce the
decomposition $\mathbf{x}_j=\mathbf{y}_j+\mathbf{u}$ [Eq.~\eqref{eq:decompose}],
which separates the undriven interacting gas from a single collective coordinate
$\mathbf{u}(t)$ that carries the drive. We use it to derive the
conditional-equilibrium NESS in Eq.~\eqref{eq:Ceq}. We then specialize to the
one-dimensional Riesz gas whose trap center is stochastically driven by either  a Gaussian white noise or a dichotomous noise. In Sec.~\ref{sec:density}, we
compute the average density profile in the NESS for both protocols. For white
noise (Sec.~\ref{sec:white}), the scaling function of the density depends on a
single parameter $\lambda$. We show that the density is always unimodal for
$k\geq-1$. For $-2<k<-1$, it changes from unimodal to bimodal at a threshold
$\lambda^*(k)$, given by the zero of a confluent hypergeometric function. This
leads to the phase diagram in Fig.~\ref{fig:phase}. For dichotomous noise
(Sec.~\ref{sec:dich}), the density has a compact support and depends on two
parameters. The first, $\ell$, is the ratio of the maximal displacement of the gas
to its size. The second, $\nu$, is the ratio of the flipping rate of the drive to
the relaxation rate of the trap. In this case, the density shows richer shapes,
such as bimodal, trimodal and flat-topped profiles, even for trapped ions ($k=1$).
We conclude in Sec.~\ref{sec:conc} with a summary and an outlook. The details of
the analysis for dichotomous noise are relegated to Appendix~\ref{sec:app-dn}.

\section{General Setup and Protocol}
\label{sec:general}

We start with the general case first, with energy function in Eq.~\eqref{eq:energy} and the corresponding overdamped Langevin equation~\eqref{eq:langevin}, valid for arbitrary interaction potential $U(|\mathbf{x}_i-\mathbf{x}_j|)$. Next we make the decomposition by writing 
\begin{equation}
    x_{j,n}(t)=y_{j,n}(t)+u_n(t)\, ,
    \label{eq:decompose}
\end{equation}
where $y_{j,n}(t)$ and $u_n(t)$ are chosen as follows. We substitute Eq.~\eqref{eq:decompose} into the Langevin equation~\eqref{eq:langevin}, and choose  $y_{j,n}(t)$ that satisfies the equation 
\begin{equation}
  \label{eq:langevin-y}
    \frac{d y_{j,n}}{dt}  = -\mu_n \, y_{j,n} +  \sum_{i \neq j}^{N} F_{j,n}(|\mathbf{y}_{i} -\mathbf{y}_{j}|)  +  \eta_{j,n}(t) \, .   
\end{equation}
Consequently, $u_n(t)$ satisfies the equation 
\begin{equation}
    \frac{du_n}{dt} = -\mu_n \, u_n + \mu_n\, R_n(t)\, .
    \label{eq:Langevin-R}
\end{equation}
Via this decomposition [Eq.~\eqref{eq:decompose}], $\{y_{j,n}(t)\}$ are completely independent of the driving force $\mu_n\, R_n(t)$. The latter affects only the dynamics of the auxiliary field 
$u_n(t)$ as in Eq.~\eqref{eq:Langevin-R}. Notice that in this decomposition, the component $u_n(t)$ is completely independent of the interaction potential $U(|\mathbf{x}_i-\mathbf{x}_j|)$. At long times, the JPDF of the $y_{j,n}(t)$ coordinates approach the equilibrium stationary state $P_\text{eq}(\{ \mathbf{y}_j\})$ given by Eq.~\eqref{eq:Gibbs}. We further assume that the driving force $\mu_n R_n(t)$ is a stationary stochastic process such that the Langevin dynamics in Eq.~\eqref{eq:Langevin-R} drives $u_n(t)$  to a stationary state with PDF $h(\mathbf{u})$. Consequently, Eq.~\eqref{eq:decompose} immediately leads to the convolution form for the stationary JPDF of the $\{\mathbf{x}_j\}$ in Eq.~\eqref{eq:Ceq}. 

This result in Eq.~\eqref{eq:Ceq} is general: it holds for arbitrary interaction potential $U(|\mathbf{x}_i-\mathbf{x}_j|)$,  arbitrary stochastic drive $\mathbf{R}(t)$, and in all dimensions. To derive more explicit results for the stationary JPDF via Eq.~\eqref{eq:Ceq}, we will now focus on some specific examples in one dimension. We consider the Riesz gas in one dimension, where the energy function in Eq.~\eqref{eq:energy} reduces to 
\begin{equation}
    E(\{x_i\},t) = \frac{\mu}{2}\,  \sum_{i=1}^N\bigl[x_i(t) - R(t)\bigr]^2 + \frac{J\, \text{sgn}(k)}{2}\sum_{i\neq j} \frac{1}{|x_i-x_j|^k}\, , 
\end{equation}
where  $k>-2$, to ensure that the gas remains confined in a harmonic trap~\cite{ADK2019}. Consequently, the equilibrium JPDF of $\{y_i\}$ is given explicitly as 
\begin{equation}
    P_\text{eq}(\{y_i\}) \!=\! \frac{1}{Z}\, \exp \left[\!-\beta  \left(\frac{\mu}{2}\,  \sum_{i=1}^N\, y_i^2 + \frac{J\, \text{sgn}(k)}{2}\sum_{i\neq j} \frac{1}{|y_i-y_j|^k}\right)\right],
    \label{eq:equli-y}
\end{equation}
where $Z$ is the normalizing partition function. 

We now turn to the auxiliary field $u(t)$ in Eq.~\eqref{eq:lange_u} that now in one dimension reads as
\begin{equation}
    \frac{du}{dt} = -\mu \, u + \mu\, R(t)\, .
    \label{eq:Langevin-u}
\end{equation}
For the driving force $\mu R(t)$ in Eq.~\eqref{eq:Langevin-u}, we consider two different protocols. 
\begin{enumerate}
    \item Driving by white noise: Here, we consider 
    \begin{equation}
        \mu R(t) = \xi(t)\, ,
        \label{eq:R-white}
    \end{equation}
    where $\xi(t)$ is a Gaussian white noise with zero mean and a correlator $\langle \xi(t)\xi(t')\rangle=2 \sigma^2\,\delta(t-t')$. In this case, $u(t)$ represents an Ornstein-Uhlenbeck (OU) process, whose stationary state is given by its equilibrium distribution 
    \begin{equation}
        h(u)= \sqrt{\frac{\mu}{2\pi \sigma^2}}\, \exp\left(-\frac{\mu\, u^2}{2\sigma^2} \right)\, .
        \label{eq:hu1}
    \end{equation}
    In this case, the stationary PDF $h(u)$ is supported over the full real line $(-\infty, \infty)$.

 \item   Driving by a dichotomous noise: Here we consider 
 \begin{equation}
     \mu R(t) = v_0\, s(t)\, ,
     \label{eq:R-dichotomous}
 \end{equation}
where $s(t)$ is a dichotomous noise that alternates between $\pm 1$ intermittently with a constant rate $\gamma$. In this case, $u(t)$ in Eq.~\eqref{eq:Langevin-u} represents the evolution of the position of a harmonically confined run-and-tumble active particle in one dimension, which has been studied extensively~\cite{TC2009,DKM2019,mlkm-vgbd}. The stationary state is known explicitly and is given by (see for example~\cite{DKM2019, SM2024}) 
\begin{equation}
        h(u) = A_\nu\frac{1}{l_0}\left[1-\left(\frac{ u}{l_0}\right)^2\right]^{\nu-1} \, \Theta(l_0-|u|) , 
    \label{eq:hu2}
\end{equation}
where 
\begin{equation}
    A_\nu = \frac{2^{1-2\nu}}{B(\nu,\nu)}=\frac{2^{1-2\nu}\,\Gamma(2\nu)}{\Gamma^2(\nu)} 
    \label{eq:Anu}
\end{equation}
is fixed by the normalization $\int_{-l_0}^{l_0}h(u)\, du =1$ and 
the two parameters are given by
\begin{equation}
    l_0=\frac{v_0}{\mu}\quad\text{and}\quad \nu =\frac{\gamma}{\mu}\, .
    \label{eq:param1}
\end{equation}
In Eq.~\eqref{eq:hu2}, for $\nu>1$, the stationary 
distribution $h(u)$ vanishes at $u=\pm l_0$, while for $\nu<1$, it diverges (but still remains integrable) at 
the two ends $u=\pm l_0$.
In Eq.~\eqref{eq:Anu}, $B(a,b)=\Gamma(a)\Gamma(b)/\Gamma(a+b)$ is the beta function and $\Gamma(c)$ is the gamma function.
Thus the stationary PDF $h(u)$ has a finite support over $(-l_0, l_0)$.  In addition, $h(u)$ is U-shaped for $\nu<1$, uniform for $\nu=1$, and dome-shaped (unimodal) for $\nu>1$. In the limit $v_0\to \infty$,
$\gamma\to \infty$, with $v_0^2/(2\gamma)= \sigma^2$ fixed, it reduces to the white noise driving.
\end{enumerate}

For these two driving protocols, knowing $P_\text{eq}(\{y_i\})$ in Eq.~\eqref{eq:equli-y} and $h(u)$ in Eqs.~\eqref{eq:hu1} or \eqref{eq:hu2} fully determines the stationary JPDF $P_\text{st}(\{x_j\})$ in one dimension [following Eq.~\eqref{eq:Ceq}] 
\begin{equation}
\label{eq:Ceq-1d}
    P_\text{st}(\{x_j\}) = \int _{-\infty}^{\infty} \, du\, \, h(u) \, P_\text{eq} (\{x_j-u\}) \, .
\end{equation}

Knowing this stationary JPDF, using Eqs.~\eqref{eq:density-NESS} and \eqref{eq:density-eq}, we now perform, in the next section, an explicit calculation of the average density profile in our one dimensional driven Riesz gas, i.e., 
\begin{equation}
    \rho_\text{st}(x)=\int_{-\infty}^\infty du\, h(u)\, \rho_\text{eq}(x-u)\, .
    \label{eq:1Ddensity}
\end{equation}

\section{Average density profile}
\label{sec:density}

To compute the average density profile $\rho_\text{st}(x)$ in Eq.~\eqref{eq:1Ddensity} in the presence of a drive, we need to know the average density $\rho_\text{eq}(x)$ in the absence of the drive. This is well known for the one-dimensional Riesz gas, which we first recall briefly. The equilibrium density $\rho_\text{eq}(x)$ is symmetric around $x=0$. In the large $N$ limit, the density is supported over a finite region  $x\in (-L_k, L_k)$, and has the scaling form~\cite{ADK2019} 
\begin{equation}
    \label{eq:equi_den_scalin}
    \rho_\text{eq}(x) = \frac{1}{L_{k}} f_{k}\left(\frac{x}{L_{k}}\right) \, ,
\end{equation}
with $L_{k}=B_k N^{\alpha_k}$, where  $\alpha_k$ depends non-monotonically on $k$ as~\cite{ADK2019}
\begin{equation} \label{alpha_k}
    \alpha_k = 
    \begin{cases}
    \displaystyle
        \frac{k}{k+2}, &\text{for}~~ k \geq 1\, ,\\[3mm]
        \displaystyle
        \frac{1}{k+2}, &\text{for}~~ -2< k \leq 1 \, ,
    \end{cases}
\end{equation}
and $B_k$ is an unimportant constant that can be computed explicitly. The scaling function  $f_k(z)$ in Eq.~\eqref{eq:equi_den_scalin} is given explicitly by~\cite{ADK2019}
\begin{equation} 
\label{eq:rho_equi}
    f_{k}(z) = A_{\gamma_k+1}\, 
    \left(1-z^2\right)^{\gamma_k} \, \Theta( \, 1-|z| \, ) \, , 
\end{equation}
where $A_{\gamma_k+1}$, given in Eq.~\eqref{eq:Anu}, is such that $\int_{-1}^1 f_k(z)\, dz=1$, and the exponent $\gamma_k$ has a non-monotonic behaviour in $k$, given by~\cite{ADK2019}   
\begin{equation}
    \gamma_k = 
        \begin{cases}
        \displaystyle
     \frac{1}{k} &\text{for}~~k\geq1\\[3mm]
     \displaystyle
          \frac{k+1}{2} & \text{for}~~-2<k<1 \, .
        \end{cases}
        \label{gamma_k} 
\end{equation} 
Note that $\gamma_k\in (-1/2,1]$. For $k>1$, the Riesz gas effectively has short-ranged interaction, while for $-2<k<1$, it has truly long-ranged interaction~\cite{ADK2019}.
This is the physical reason why the field theories are different for $k>1$ (effectively short-ranged)
and $k<1$ (truly long-ranged).  Below we discuss the two cases of driving separately.

\subsection{Driving by white noise}
\label{sec:white}

In this case, using $h(u)$ from Eq.~\eqref{eq:hu1} and $\rho_\text{eq}(x)$ from Eqs.~\eqref{eq:equi_den_scalin}, and \eqref{eq:rho_equi}, in Eq.~\eqref{eq:1Ddensity}, we get
\begin{equation}
    \rho_\text{st}(x)=\frac{A_{\gamma_k+1}}{L_k} \sqrt{\frac{\mu}{2\pi\sigma^2}}\int_{x-L_k}^{x+L_k}  e^{-\frac{\mu u^2}{2\sigma^2}}\,  \left[1-\left(\frac{x-u}{L_k}\right)^2\right]^{\gamma_k} du\, .
    \label{eq:rst1}
\end{equation}
Making a change of variable $(x-u)/L_k=w$, Eq.~\eqref{eq:rst1} can also be written in the scaling form
\begin{equation}
    \label{eq:st_den_scalin}
    \rho_\text{st}(x) = \frac{1}{L_{k}} f_{k,\lambda}\left(\frac{x}{L_{k}}\right) \, .
\end{equation}
The scaling function $f_{k,\lambda}(z)$, characterized by the dimensionless tuning parameter
\begin{equation}
    \lambda=\frac{\mu L_k^2}{2\sigma^2}\, ,
    \label{eq:lambda}
\end{equation}
is given by
\begin{equation}
    f_{k,\lambda}(z)= A_{\gamma_k+1} \, \sqrt{\frac{\lambda}{\pi}}\int_{-1}^{1}  e^{-\lambda (z-w)^2}\,  \left[1-w^2\right]^{\gamma_k} dw\, .
    \label{eq:rst2}
\end{equation}

In the case of the white noise driving, when $\sigma\to 0$, i.e.,
$\lambda\to \infty$ via Eq.~\eqref{eq:lambda}, we get $h(u)\to \delta(u)$ from Eq.~\eqref{eq:hu1}. Therefore, the scaling function
$f_{k, \infty}(z)= f_k(z)$ where $f_k(z)$ characterizes the equilibrium average density in Eqs.~\eqref{eq:equi_den_scalin} and \eqref{eq:rho_equi}. We will see below that as a function of the tuning parameter $\lambda$, the scaling function $f_{k,\lambda}(z)$ undergoes an interesting shape transition between having a maximum and a minimum at the origin $z=0$. While a similar shape transition has been seen earlier in the noninteracting case with a dichotomous drive~\cite{SM2024}, it is absent there for any Gaussian noise drive. Therefore, the shape transition seen here for the white noise drive is entirely due to the strong repulsive pair interaction.

To investigate the shape transition, let us look at the curvature of $f_{k,\lambda}(z)$ at $z=0$. The second derivative $f_{k,\lambda}''(0)$ is given by
\begin{equation}
    f_{k,\lambda}''(0)=-2A_{\gamma_k+1} \Gamma (1+\gamma_k) \, \lambda^{3/2}\, _1\tilde{F}_1\left(\frac{3}{2}; \frac{3}{2}+\gamma_k;-\lambda\right)\, ,
    \label{eq:rst''}
\end{equation}
where $_1\tilde{F}_1(a;b,z)$ is the regularized confluent Kummer hypergeometric function~\cite{NIST:DLMF},
\begin{equation}
 _1\tilde{F}_1(a;b;z) =\frac{1}{\Gamma(b)}\sum_{n=0}^\infty   \frac{(a)_n}{(b)_n}\, \frac{z^n}{n!}\, ,
 \label{eq:1F1}
\end{equation}
with $(a)_n=a (a+1)(a+2)\dots (a+n-1)$ being the Pochhammer symbol and $(a)_0=1$.

For $\gamma_k >0$, which corresponds to $k>-1$ [Eq.~\eqref{gamma_k}], from the integral representation
\begin{equation}
    _1\tilde{F}_1(a;a+\gamma_k;-\lambda) \!=\!\frac{1}{\Gamma(a)\, \Gamma(\gamma_k)}\int_0^1 t^{a-1}\, (1-t)^{\gamma_k-1}\, e^{-\lambda t}\, dt >0 ,
\end{equation}
for $a>0$, it follows that $f_{k,\lambda}''(0) <0$ for all values of $\lambda=\mu L_k^2/(2\sigma^2)$. This means that the density has a local maximum at the origin. For the case, $\gamma_k=0$, i.e., for $k=-1$ (one-dimensional one-component plasma), from the power series expansion in Eq.~\eqref{eq:1F1}, it is easy to see that $_1\tilde{F}_1(a;a,-\lambda)=e^{-\lambda}/\Gamma(a) >0$ for $a>0$, implying the density again has a local maximum at the origin, i.e.,  $f_{k,\lambda}''(0) <0$.

On the other hand, as we will see below, for $\gamma_k<0$, i.e., $-2<k<-1$, the density profile undergoes an interesting unimodal to bimodal shape transition characterized by the sign change of $\rho_\text{st}''(0)$ from negative to positive as a function of the dimensionless tuning parameter $\lambda$. 
For $\gamma_k<0$, it is convenient to use Kummer's transformation,
${}_1\tilde{F}_1(a;b;-\lambda)=e^{-\lambda}\,{}_1\tilde{F}_1(b-a;b;\lambda)$, which recasts
Eq.~\eqref{eq:rst''} as
\begin{equation}
    f_{k,\lambda}''(0)=-2 A_{\gamma_k+1}\,\Gamma(1+\gamma_k)\,\lambda^{3/2}\;
    e^{-\lambda}\;{}_1\tilde{F}_1\!\left(\gamma_k;\tfrac{3}{2}+\gamma_k;\lambda\right) \, .
    \label{eq:rst''-kummer}
\end{equation}
Since the prefactor in Eq.~\eqref{eq:rst''-kummer} is negative, the sign of
$f_{k,\lambda}''(0)$ is opposite to that of ${}_1\tilde{F}_1(\gamma_k;\tfrac32+\gamma_k;\lambda)$. For our range $-0.5<\gamma_k<0$, every
Pochhammer symbol $(\gamma_k)_n=-|\gamma_k|(\gamma_k+1)_{n-1}$ with $n\geq 1$ is
negative. The power
series of the confluent hypergeometric function in Eq.~\eqref{eq:1F1} therefore takes the form
\begin{equation}
    {}_1\tilde{F}_1\!\left(\gamma_k;\tfrac{3}{2}+\gamma_k;\lambda\right)
    =\frac{1}{\Gamma\!\left(\frac32+\gamma_k\right)}
    \left[1-|\gamma_k|\sum_{n=1}^{\infty}\frac{(\gamma_k+1)_{n-1}}{\left(\frac32+\gamma_k\right)_n}\,
    \frac{\lambda^n}{n!}\right] .
    \label{eq:1F1-series}
\end{equation}
The sum in Eq.~\eqref{eq:1F1-series} has only positive coefficients, so it increases strictly
with $\lambda$ and grows without bound as $\lambda\to\infty$. Consequently,
${}_1\tilde{F}_1(\gamma_k;\tfrac32+\gamma_k;\lambda)$ decreases strictly from
$1/\Gamma(\tfrac32+\gamma_k)>0$ at $\lambda=0$ to $-\infty$ as $\lambda\to\infty$, and vanishes
at exactly one point $\lambda^*(k)$, determined by
\begin{equation}
    {}_1\tilde{F}_1\!\left(\gamma_k;\tfrac{3}{2}+\gamma_k;\lambda^*\right)=0\, .
    \label{eq:lambda-star}
\end{equation}
It then follows from Eq.~\eqref{eq:rst''-kummer} that $f_{k,\lambda}''(0)<0$ for
$0<\lambda<\lambda^*$, i.e., the origin is a local maximum of the density, whereas
$f_{k,\lambda}''(0)>0$ for $\lambda>\lambda^*$, where the origin becomes a local minimum accompanied 
by two symmetric maxima, i.e., the density profile is bimodal.
It is important to note that the presence of a bimodal shape for driving by white noise is entirely due to interactions, which is absent for the noninteracting gas~\cite{SM2024}.

\begin{figure*}[t]
    \centering
    \includegraphics[width=\textwidth]{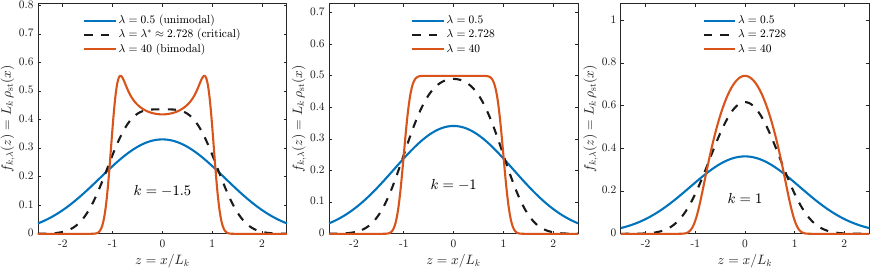}
    \caption{Scaling function $f_{k,\lambda}(z)=L_k\,\rho_\text{st}(x)$ of the stationary density
    of a one-dimensional Riesz gas in a harmonic trap whose center is driven by Gaussian white
    noise [Eqs.~\eqref{eq:R-white} and \eqref{eq:hu1}], as a function of $z=x/L_k$
    [Eq.~\eqref{eq:st_den_scalin}], for $k=-1.5$, $-1$ and $1$ (left to right), i.e.,
    $\gamma_k=-\tfrac14$, $0$ and $1$ [Eq.~\eqref{gamma_k}]. The curves are obtained by
    numerically evaluating Eq.~\eqref{eq:rst2} with $A_{\gamma_k+1}=\Gamma(\gamma_k+\tfrac32)/[\sqrt{\pi}\,\Gamma(\gamma_k+1)]$, so that
    $\int_{-\infty}^{\infty} f_{k,\lambda}(z)\,dz=1$, for three values of $\lambda=\mu L_k^2/(2\sigma^2)$
    [Eq.~\eqref{eq:lambda}]: $\lambda=0.5$ (solid blue), $\lambda=2.728$ (dashed black) and
    $\lambda=40$ (solid orange). The middle value is the critical point $\lambda^*\simeq2.728$
    of $k=-1.5$, obtained from Eq.~\eqref{eq:lambda-star}. For $k=-1.5$, the profile is
    unimodal for $\lambda<\lambda^*$, its curvature at the origin vanishes at $\lambda=\lambda^*$,
    and it is bimodal for $\lambda>\lambda^*$, with two symmetric maxima near the edges
    $z=\pm1$ that reflect the U-shaped equilibrium profile $f_k(z)\propto(1-z^2)^{-1/4}$
    [Eq.~\eqref{eq:rho_equi}]. For $k=-1$ and $k=1$, the profile remains unimodal for all
    three values of $\lambda$, consistent with Fig.~\ref{fig:phase}. As $\lambda$ increases,
    i.e., as the drive weakens, $f_{k,\lambda}(z)$ approaches the equilibrium profile $f_k(z)$,
    which is flat, $f_{-1}(z)=\tfrac12$, for $k=-1$ and parabolic,
    $f_1(z)=\tfrac34(1-z^2)$, for $k=1$.}
    \label{fig:profiles}
\end{figure*}    

The phase diagram in the $(\lambda,k)$ plane that separates the unimodal from the bimodal shape of the density profile is shown in Fig.~\ref{fig:phase}. The 
structure of the density profile follows from the convolution in Eq.~\eqref{eq:1Ddensity}. The stationary density is
the equilibrium profile $\rho_\text{eq}(x)$ [Eqs.~\eqref{eq:equi_den_scalin} and \eqref{eq:rho_equi}] smeared by the Gaussian $h(u)$ in Eq.~\eqref{eq:hu1},
whose width $\sigma/\sqrt{\mu}$ is set by the strength of the drive. For $\gamma_k\geq0$, i.e., $k\geq-1$, both $\rho_\text{eq}(x)$ and $h(u)$ are symmetric and unimodal about the origin. Therefore, their convolution $\rho_\text{st}(x)$, by Wintner's theorem~\cite{Wintner1938,Dharmadhikari1988, Purkayastha1998}, is also symmetric and unimodal. Moreover, the Gaussian smoothing makes $\rho_\text{st}(x)$ analytic, so it cannot be flat over any interval. Hence $\rho_\text{st}(x)$ has a single maximum, located at the origin, for every value of $\lambda$. For $\gamma_k<0$, i.e., $-2<k<-1$, the equilibrium
profile in Eq.~\eqref{eq:rho_equi} is instead U-shaped, which has a minimum at the center and
integrable divergences at the edges $x=\pm L_k$. A strong drive ($\lambda<\lambda^*$) washes out
this accumulation of particles near the edges and leaves a single central peak; a numerical
evaluation of Eq.~\eqref{eq:rst2} confirms that no other maxima appear in this regime. A weak
drive ($\lambda>\lambda^*$) preserves the edge accumulation, and the density becomes bimodal. The
threshold $\lambda^*(k)$ increases with $k$ and diverges as $k\to-1^-$. As $k\to -2$, we have $\lambda^*\to \lambda_\text{min}=1.57995684\dots$. Near $\lambda^*=\lambda_\text{min}$, Taylor expanding Eq.~\eqref{eq:lambda-star} around $\gamma_k =-1/2$ and $\lambda^*=\lambda_\text{min}$, 
we have $k\simeq -2 + c \,(\lambda^*-\lambda_\text{min})$, where $c=0.6082255\dots$. On the other hand, when $k\to -1$, i.e., $\gamma_k\to 0$, using the asymptotic expansion~\cite{abramowitz1965handbook}, for large $z$, ${}_1\tilde{F}_1\!\left(a;b;z\right)\simeq z^{-a}/\Gamma(b-a) + e^{z} z^{a-b}/\Gamma(a)$, we get $k\simeq -1-4 {\lambda^*}^{3/2} e^{-\lambda^*}/\sqrt{\pi}$. Finally, since $L_k=B_kN^{\alpha_k}$ with $\alpha_k=1/(k+2)$ for $-2<k<-1$
[Eq.~\eqref{alpha_k}], $\lambda$ grows as $N^{2/(k+2)}$ at fixed $\sigma$. Thus, for a given drive
strength, a sufficiently large gas is always bimodal. Equivalently, the profile remains unimodal
only if $\sigma^2>\mu L_k^2/[2\lambda^*(k)]$, a threshold that grows with $N$.

The phase diagram in Fig.~\ref{fig:phase} emphasizes whether the origin is a maximum or a minimum of the density.  We now choose three representative values of $k$ and then present the stationary density profile for again three representative values of $\lambda$ for each $k$. We plot the scaling function associated with the density, $f_{k,\lambda}(z)$ from Eq.~\eqref{eq:rst2}, in Fig.~\ref{fig:profiles} for $k=-1.5$, $-1$, and $1$ at three values of $\lambda$ that contain the threshold $\lambda^*\simeq2.728$ of $k=-1.5$. For a strong drive (e.g., $\lambda=0.5$), the three profiles are qualitatively similar, i.e., all are unimodal. For $k=\pm 1$, the scaling function $f_{k,\lambda}(z)$ associated with the density can be evaluated explicitly in closed form which we describe below. 

\begin{enumerate}

\item[(a)] For $k=-1$, which corresponds to the one-dimensional one-component plasma, Eq.~\eqref{eq:rst2} can be evaluated in closed form as 
\begin{equation}
f_{-1,\lambda}(z)=\tfrac14\bigl[\mathrm{erf}\bigl(\sqrt{\lambda}\,(1+z)\bigr)+\mathrm{erf}\bigl(\sqrt{\lambda}\,(1-z)\bigr)\bigr]. 
\end{equation}
For large $\lambda$, $f_{-1,\lambda}(z)$ drops from a plateau at the value $1/2$ in the bulk to near zero around the edges $z=\pm 1$ over a scale $1/\sqrt{\lambda}$ [see Fig.~\ref{fig:profiles} (middle) for $\lambda=40$].

\item[(b)] The case $k=1$ corresponds to the trapped ions, where substituting  $f_1(z)=\tfrac34(1-z^2)$ from Eq.~\eqref{eq:rho_equi} in Eq.~\eqref{eq:rst2} and performing the integral,  we get the explicit expression, 
\begin{eqnarray}
f_{1,\lambda}(z)&=&\frac{3}{4}\Biggl[\Bigl(1-z^2-\frac{1}{2\lambda}\Bigr)
\nonumber\\
&&\times\frac{\mathrm{erf}\bigl(\sqrt{\lambda}\,(1+z)\bigr)+\mathrm{erf}\bigl(\sqrt{\lambda}\,(1-z)\bigr)}{2}
\nonumber\\
&&+\frac{(1-z)\,e^{-\lambda(1+z)^2}+(1+z)\,e^{-\lambda(1-z)^2}}{2\sqrt{\pi\lambda}}\Biggr] .
\label{eq:f1-closed}
\end{eqnarray}

\end{enumerate}

For both $k=\pm 1$, the origin remains a maximum for every $\lambda$, as shown above. On the other hand, for $k=-3/2$, for which $\gamma_k=-1/4$, the density exhibits the shape transition. Below the threshold, the profile has a single maximum at the origin. At $\lambda=\lambda^*$, the curvature at the origin vanishes and the top of the profile becomes flat. Above the threshold, the central maximum splits into two symmetric maxima that move continuously toward the edges as $\lambda$ increases, and the center becomes a local minimum.

\subsection{Driving by dichotomous noise}
\label{sec:dich}

We now discuss the dichotomous drive in Eq.~\eqref{eq:R-dichotomous}. 
The calculation follows the same steps as for the white noise, namely using 
Eq.~\eqref{eq:1Ddensity} where $\rho_{\rm eq}(x)$ is the same as before, and the only change is
in $h(u)$ which is now given by Eq.~\eqref{eq:hu2}. The Gaussian stationary state of the Ornstein-Uhlenbeck process is replaced by the stationary distribution $h(u)$ in Eq.~\eqref{eq:hu2} of a harmonically confined run-and-tumble particle.
Note that $h(u)$ has the same form as the equilibrium density in Eqs.~\eqref{eq:equi_den_scalin} and \eqref{eq:rho_equi}, upon identifying $L_k$ and $\gamma_k$  with $l_0$ and $\nu-1$ respectively. Substituting Eq.~\eqref{eq:hu2} into Eq.~\eqref{eq:1Ddensity}, we get
\begin{align}
\rho_\text{st}(x)=\frac{A_\nu\,A_{\gamma_k+1}}{L_k\,l_0}\int_{u_-}^{u_+}
&\Bigl[1-\Bigl(\frac{u}{l_0}\Bigr)^2\Bigr]^{\nu-1}
\nonumber\\
\times&\Bigl[1-\Bigl(\frac{x-u}{L_k}\Bigr)^2\Bigr]^{\gamma_k}du ,
\label{eq:rst1-dich}
\end{align}
\begin{figure}[t]
    \centering
    \includegraphics[width=\columnwidth]{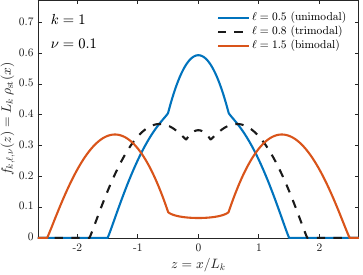}\\[2mm]
    \includegraphics[width=\columnwidth]{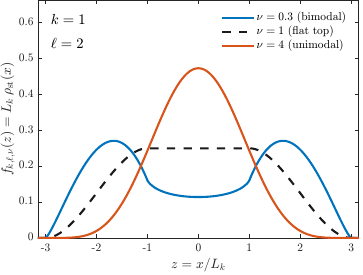}
    \caption{Scaling function $f_{k,\ell,\nu}(z)=L_k\,\rho_\text{st}(x)$ of the
    stationary density of trapped ions [$k=1$, i.e., $\gamma_k=1$,
    Eq.~\eqref{gamma_k}] in a harmonic trap whose center is driven by dichotomous
    noise [Eqs.~\eqref{eq:R-dichotomous} and \eqref{eq:hu2}], as a function of
    $z=x/L_k$ [Eq.~\eqref{eq:st_den_scalin-dich}]. The curves are obtained by
    numerically evaluating Eq.~\eqref{eq:rst2-dich}. The parameters $\ell=v_0/(\mu L_k)$ and
    $\nu=\gamma/\mu$ are defined in Eq.~\eqref{eq:ell-nu}, and each profile is
    supported on $|z|\leq1+\ell$.
    Top: slow switching, $\nu=0.1$, for $\ell=0.5$ (solid blue), $\ell=0.8$
    (dashed black) and $\ell=1.5$ (solid orange) displaying interesting unimodal, trimodal and bimodal shapes respectively.
    Bottom: fixed $\ell=2$, for $\nu=0.3$ (solid blue), $\nu=1$ (dashed black) and
    $\nu=4$ (solid orange) displaying interesting bimodal, flat and unimodal shapes.}
    \label{fig:profiles-dich}
\end{figure}
which is supported in the interval $x \in [-L_k-l_0,L_k+l_0]$ and $\rho_\text{st}(x)=0$ outside this support. 
The limits $u_\pm$ of the integration in Eq.~\eqref{eq:rst1-dich} are given by the condition that both the factors in the integrand are non-zero and real, i.e., $u_-=\max(-l_0,\,x-L_k)$ and $u_+=\min(l_0,\,x+L_k)$. Hence, in contrast to the white-noise drive, where the density has Gaussian tails extending over the whole real line, the stationary density now has a finite support: since the gas is displaced rigidly by at most $l_0$, no particle is found farther than $l_0$ beyond the edges $\pm L_k$ of the equilibrium density.
Making the same change of variable $(x-u)/L_k=w$ as before, Eq.~\eqref{eq:rst1-dich} takes the scaling form
\begin{equation}
    \rho_\text{st}(x)=\frac{1}{L_k}\,f_{k,\ell,\nu}\Bigl(\frac{x}{L_k}\Bigr) ,
    \label{eq:st_den_scalin-dich}
\end{equation}
where the scaling function now depends on two dimensionless parameters,
\begin{equation}
    \ell=\frac{l_0}{L_k}=\frac{v_0}{\mu L_k}
    \quad\text{and}\quad
    \nu=\frac{\gamma}{\mu} .
    \label{eq:ell-nu}
\end{equation}
The first parameter $\ell$ compares the maximal displacement $l_0$ of the gas with its size $L_k$, and the second parameter $\nu$, already introduced in Eq.~\eqref{eq:param1}, compares the switching rate $\gamma$ of the drive with the relaxation rate $\mu$ of the trap. The scaling function in Eq.~\eqref{eq:st_den_scalin-dich} is supported in the interval $z\in [-1-\ell, 1+\ell]$, and is given by
\begin{equation}
    f_{k,\ell,\nu}(z)=\frac{A_{\gamma_k+1}\,A_\nu}{\ell}\int_{w_-}^{w_+}
    \Bigl[1-\Bigl(\frac{z-w}{\ell}\Bigr)^2\Bigr]^{\nu-1} \bigl(1-w^2\bigr)^{\gamma_k} dw \,.
    \label{eq:rst2-dich}
\end{equation}
Outside the support, $f_{k,\ell,\nu}(z)=0$.  
The two limits of the integral become $w_-=\max(-1,\,z-\ell)$ and $w_+=\min(1,\,z+\ell)$. With a change of variable $w\to-w$ in the integral in Eq.~\eqref{eq:rst2-dich}, it is easy to see that $f_{k,\ell,\nu}(z)$ is symmetric about $z\to -z$. 

Equation~\eqref{eq:rst2-dich} is the analog of Eq.~\eqref{eq:rst2}, with the Gaussian kernel of width $\lambda^{-1/2}$ replaced by a kernel of length scale $\ell$ supported on $|z-w|<\ell$. In the limit $\ell\to0$, this kernel concentrates at $w=z$, and $f_{k,\ell,\nu}(z)$ reduces to the equilibrium scaling function $f_k(z)$ in Eq.~\eqref{eq:rho_equi}. The same
happens for fast switching, $\nu\to\infty$ at fixed $\ell$. The trap
center then flips too fast for the gas to follow, the factor
$[1-(z-w)^2/\ell^2]^{\nu-1}$ in the kernel becomes sharply peaked at
$w=z$, and $f_{k,\ell,\nu}(z)$ again reduces to $f_k(z)$ for any $k$.\\

\noindent \textit{Shape transition in the case of dichotomous noise.---} We now ask the same question as for white noise, i.e., whether the origin $z=0$ is a
maximum or a minimum of $f_{k,\ell,\nu}(z)$ given in Eq.~\eqref{eq:rst2-dich}? Two features make the
dichotomous case richer. First, the kernel in Eq.~\eqref{eq:rst2-dich} is varied over the dimensionless 
length scale $\ell$ that compares the length scale of $u$ to that of the equilibrium profile. Therefore, one expects interesting change in the shape of the density as $\ell$ is varied across unity. Second, the Gaussian kernel in
Eq.~\eqref{eq:rst2} always has its maximum at the center, whereas the kernel
in Eq.~\eqref{eq:rst2-dich} is U-shaped for $\nu<1$, flat for $\nu=1$, and
unimodal for $\nu>1$. The stationary density is therefore the convolution of two profiles of the same family, with exponents $\gamma_k$ and $\nu-1$, and the relative
length scale $\ell$. We provide the details of analysis of  $f_{k,\ell,\nu}''(0)$ in Appendix~\ref{sec:app-dn}. 

\begin{figure}[tb]
    \centering
    \includegraphics[width=\columnwidth]{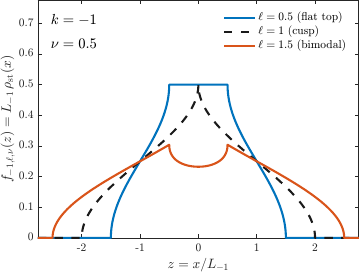}\\[2mm]
    \includegraphics[width=\columnwidth]{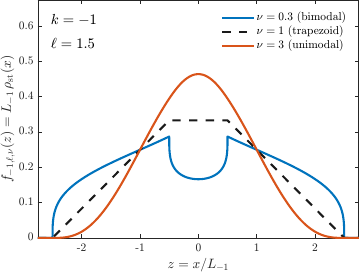}
    \caption{Scaling function $f_{-1,\ell,\nu}(z)=L_{-1}\,\rho_\text{st}(x)$ of the
    stationary density of the one-dimensional one-component plasma ($k=-1$) in a
    harmonic trap whose center is driven by dichotomous noise
    [Eqs.~\eqref{eq:R-dichotomous} and \eqref{eq:hu2}], as a function of
    $z=x/L_{-1}$, obtained from the exact result in Eq.~\eqref{eq:ocp-exact}.
    Top: $\nu=0.5$, for $\ell=0.5$ (solid blue), $\ell=1$ (dashed black) and
    $\ell=1.5$ (solid orange). 
    Bottom: $\ell=1.5$, for $\nu=0.3$ (solid blue), $\nu=1$ (dashed black) and
    $\nu=3$ (solid orange), displaying bimodal, trapezoidal and unimodal profiles,
    respectively.}
    \label{fig:ocp}
\end{figure}

Figure~\ref{fig:profiles-dich} illustrates these features for trapped ions
($k=1$), whose equilibrium profile is the parabola $f_1(z)=\tfrac34(1-z^2)$.
Consider first slow switching, $\nu=0.1$ (top panel). The gas then has enough
time to follow each position $\pm l_0$ of the trap center before the next flip,
so $u$ spends most of its time near $\pm l_0$ [Eq.~\eqref{eq:hu2}]. The density
is therefore close to the superposition $\tfrac12[f_1(z-\ell)+f_1(z+\ell)]$ of
two copies of the equilibrium profile, displaced by $\pm\ell$. For $\ell<1$, the
two copies overlap in the central region $|z|<1-\ell$, and the density there
keeps the curvature of the equilibrium profile. The bottom panel shows the effect of $\nu$ at fixed $\ell=2$. For
$\nu=0.3$, $h(u)$ is still U-shaped, and the profile is bimodal. For $\nu=1$,
$h(u)$ is uniform on $(-l_0,l_0)$. Whenever the whole gas lies inside this
window, i.e., for $|z|\leq\ell-1$, the density is exactly
$f_{k,\ell,1}(z)=1/(2\ell)$, independent of $k$, which gives the flat top. For
$\nu=4$, the trap center flips faster than the gas can follow, so $u$ remains
close to the origin, $h(u)$ is peaked at $u=0$, and the profile is unimodal.
In contrast, for a white-noise drive the density of trapped ions
is always unimodal (Fig.~\ref{fig:profiles}), so the bimodal and trimodal
profiles above are specific to the dichotomous drive. It is also worth mentioning that although bimodal shape can occur in noninteracting gases subject to dichotomous noise, the trimodal shape is solely due to the remarkable interplay between interactions and the dichotomous drive.

\textit{Explicit analytical computation for $k=-1$ (one dimensional one component plasma.---}
For the one-dimensional one-component plasma, $k=-1$, the scaling function in
Eq.~\eqref{eq:rst2-dich} can be computed explicitly. In this case $\gamma_k=0$
[Eq.~\eqref{gamma_k}] and $A_{\gamma_k+1}=A_1=\tfrac12$ [Eq.~\eqref{eq:Anu}], so
that the equilibrium profile in Eq.~\eqref{eq:rho_equi} is flat,
$f_{-1}(z)=\tfrac12\,\Theta(1-|z|)$. Equation~\eqref{eq:rst2-dich} then reduces to
\begin{equation}
    f_{-1,\ell,\nu}(z)=\frac{A_\nu}{2\ell}\int_{w_-}^{w_+}
    \Bigl[1-\Bigl(\frac{z-w}{\ell}\Bigr)^2\Bigr]^{\nu-1} dw .
    \label{eq:ocp-int}
\end{equation}
With the change of variable $t=(\ell+z-w)/(2\ell)$, we have
$1-[(z-w)/\ell]^2=4t(1-t)$ and $dw=-2\ell\,dt$. Using
$A_\nu=2^{1-2\nu}/B(\nu,\nu)$ from Eq.~\eqref{eq:Anu}, Eq.~\eqref{eq:ocp-int}
becomes
\begin{equation}
    f_{-1,\ell,\nu}(z)=\frac{1}{2B(\nu,\nu)}\int_{p_-}^{p_+}
    [t(1-t)]^{\nu-1}\,\Theta(t)\,\Theta(1-t)\,dt ,
    \label{eq:ocp-beta}
\end{equation}
where $p_\pm(z)=(\ell+z\pm1)/(2\ell)$, recalling that $B(a,b)$ is the beta function.  
The step functions $\Theta(t)\,\Theta(1-t)$ in Eq.~\eqref{eq:ocp-beta}
enforce $|z-w|\le\ell$, i.e., the support of the kernel. The integral
over $w$ in Eq.~\eqref{eq:ocp-int} can therefore be extended to the
whole support of the equilibrium profile, $w\in[-1,1]$. Under the change
of variable, $w=1$ and $w=-1$ map to $t=p_-$ and $t=p_+$, respectively,
which gives the limits of the integral in Eq.~\eqref{eq:ocp-beta}.
% \textcolor{red}{In Eq.~\eqref{eq:ocp-beta}, we have extended the integral over $w$ in
% Eq.~\eqref{eq:ocp-int} to the whole support of the equilibrium profile,
% $w\in[-1,1]$, and inserted the step functions $\Theta(t)\,\Theta(1-t)$,
% which enforce $|z-w|\le\ell$, i.e., the support of the kernel. Under the
% change of variable, $w=1$ and $w=-1$ map to $t=p_-$ and $t=p_+$,
% respectively, which gives the limits of the integral in
% Eq.~\eqref{eq:ocp-beta}.}
Writing the integral in
Eq.~\eqref{eq:ocp-beta} as the difference of two integrals starting from $t=0$, we obtain
\begin{equation}
    f_{-1,\ell,\nu}(z)=\frac12\Bigl[I_{p_+(z)}(\nu,\nu)-I_{p_-(z)}(\nu,\nu)\Bigr]\,,
    \label{eq:ocp-exact}
\end{equation}
where $I_p(\nu,\nu)$ is the regularized incomplete beta function, defined as
\begin{equation}
    I_p(\nu,\nu)=
    \begin{cases}
    \displaystyle
    0 &\text{for } p\le 0\, ,\\[2mm]
    \displaystyle
    \frac{1}{B(\nu,\nu)}\int_0^{p}t^{\nu-1}(1-t)^{\nu-1}\,dt &\text{for }0<p<1,\\[2mm]
    \displaystyle
    1 &\text{for } p\ge 1\, .
    \end{cases}
    \label{eq:Ibeta}
\end{equation}

Equation~\eqref{eq:ocp-exact} is the dichotomous counterpart of the
error-function result for white noise in Sec.~\ref{sec:white}. The resulting
profiles are shown in Fig.~\ref{fig:ocp}.

\begin{figure}[tb]
    \centering
    \includegraphics[width=\columnwidth]{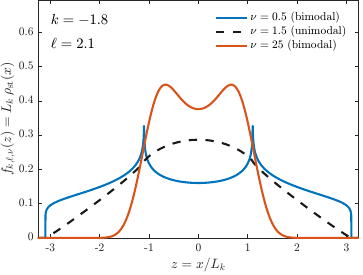}
    \caption{Re-entrant shape transition of the stationary density for dichotomous
    driving. The scaling function $f_{k,\ell,\nu}(z)=L_k\,\rho_\text{st}(x)$
    [Eq.~\eqref{eq:st_den_scalin-dich}] is obtained by numerically evaluating
    Eq.~\eqref{eq:rst2-dich} for $k=-1.8$, i.e., $\gamma_k=-0.4$
    [Eq.~\eqref{gamma_k}], and $\ell=2.1$ [Eq.~\eqref{eq:ell-nu}], for
    $\nu=0.5$ (solid blue), $\nu=1.5$ (dashed black) and $\nu=25$ (solid orange).
    As $\nu$ increases, the origin changes from a minimum to a maximum and back to
    a minimum, i.e., the profile goes from bimodal to unimodal and back to bimodal.}
    \label{fig:reentrant}
\end{figure}

We also uncover a rich re-entrant shape transition as $\nu$ is varied, for
$-2<k<-1$ and $\ell>1$. For $0<\nu<1$, the density has a minimum at the
origin, whereas for $\nu$ above 1 (at least up to $\nu=2$) it has a
maximum there. As $\nu$ is increased further, the maximum at the origin
flips back to a minimum (Appendix~\ref{sec:app-dn}). This re-entrant
shape transition is illustrated in Fig.~\ref{fig:reentrant} for a set of representative parameters. 

\section{Conclusions and Outlook}
\label{sec:conc}

We have studied a gas of $N$ interacting Brownian particles confined in a
harmonic trap whose center is driven by an arbitrary stochastic
protocol. We have shown that for  pairwise interactions that depend only on relative positions, a stationary stochastic modulation of the trap center drives the system to a nonequilibrium stationary state (NESS). The JPDF of the positions of the particles in the NESS has a special conditional-equilibrium form in
Eq.~\eqref{eq:Ceq}. We then considered a well-studied interacting gas, namely, the Riesz gas, where we obtained the average density
explicitly. For a white-noise drive, it depends on the single parameter
$\lambda$, which compares the size of the gas with the typical
displacement of the gas caused by the drive. The density is always unimodal for $k\geq-1$,
whereas for $-2<k<-1$ it becomes bimodal above a unique threshold
$\lambda^*(k)$,
an effect absent without interactions.  For a dichotomous drive, the density has compact support and
depends on two parameters: the ratio $\ell$ of the maximal displacement
of the gas to its size, and the ratio $\nu$ of the switching rate to the
relaxation rate of the trap. The shapes are then richer. Even trapped
ions ($k=1$) can be bimodal or trimodal,
which never happens under white noise. For $-2<k<-1$ and $\ell>1$, the
profile goes from bimodal to unimodal and back to bimodal as $\nu$
increases.

The same framework gives other observables of the driven gas from known
equilibrium results alone. A simple example is the position $x_\text{max}$
of the rightmost particle. Since $x_\text{max}=y_\text{max}+u$, where
$y_\text{max}$ has its equilibrium distribution and is independent of $u$,
\begin{equation}
\text{Prob}[x_\text{max}\le M]=\int_{-\infty}^{\infty}du\,h(u)\,
Q_\text{eq}(M-u) ,
\label{eq:xmax}
\end{equation}
where $Q_\text{eq}(y)$ is the cumulative distribution of $y_\text{max}$ in
the undriven gas. For large $N$, $y_\text{max}$ fluctuates around the edge
$L_k$ of the equilibrium density on scales much smaller than
$L_k$~\cite{ADK2019, KKK2021, KKK2022}. In the scaling regime considered
here, where the drive displaces the gas by distances comparable to its size
(fixed $\lambda$ or $\ell$), these fluctuations are negligible, and
$Q_\text{eq}(y)\simeq\Theta(y-L_k)$. The PDF of $x_\text{max}$ is then
simply $h(x_\text{max}-L_k)$. Thus, the only inputs needed are $h(u)$ and
the location $L_k$ of the edge in equilibrium.  The extreme statistics
are thus dominated by the drive, and a measurement of $x_\text{max}$ gives
direct access to $h(u)$. The full counting statistics~\cite{KKK204} can be
obtained in the same way. Other driving protocols require only the
stationary distribution of $u(t)$. These
include stochastic resetting of the trap center~\cite{EMS2020}, already
implemented with optical traps~\cite{Besga2020,talfriedman2020}, colored or
heavy-tailed noises, and multistate switching protocols. The formalism also
applies in higher dimensions with anisotropic
traps~\cite{CHAFAI2022126367,BYUN2026130813}, which makes two- and
three-dimensional Coulomb and Riesz gases~\cite{Serfaty2024, Lewin2022}
natural next candidates.

Finally, our results are directly relevant for experiments. In ion traps, a
spatially uniform fluctuating electric field displaces the trap center and
couples only to the center-of-mass motion of the ion
crystal~\cite{turchette2000,Brownnutt2015}. % NEW
This is precisely the situation described by Eq.~\eqref{eq:energy}, with
$k=1$~\cite{ESG2000, SLW2018, AAD2026, MBD2026}. A controlled noisy voltage on
the trap electrodes would realize either of the two drives studied here, and the
predicted shape changes of the ion density could then be tested directly.
Colloids in optical traps, whose position and stiffness can be controlled in
time~\cite{Besga2020}, 
and dipolar gases ($k=3$) offer further realizations. Extending the present
approach to quantum gases in randomly moving traps, where the
harmonic-potential theorem~\cite{Dobson1994} guarantees the same separation of
the center-of-mass motion, is another natural direction.

\section*{Acknowledgments}
MK acknowledges the support of the Department of Atomic Energy, Government of
India, under project no. RTI4001. SNM and SS acknowledge the support from the
Science and Engineering Research Board (SERB, Government of India), under the
VAJRA faculty scheme (No. VJR/2017/000110). SNM acknowledges support from
ANR Grant No. ANR-23-CE30-0020-01 EDIPS. This research was supported in part
by grant NSF PHY-2309135 to the Kavli Institute for Theoretical Physics (KITP).

\appendix

\section{Detailed analysis for driving by dichotomous noise}
\label{sec:app-dn}

In this appendix, we analyze the scaling function $f_{k,\ell, \nu}(z)$ in detail. The limits $w_\mp$ of the integral in Eq.~\eqref{eq:rst2-dich} can be explicitly written as
\begin{align}
    w_- &=\begin{cases}
        -1 &\text{for}\quad -1-\ell < z < -1+\ell\, ,\\[2mm]
        z-\ell &\text{for}\quad -1 +\ell < z <1+\ell\, ,
    \end{cases}
    \intertext{and}
    w_+ &= \begin{cases}
        z+\ell &\text{for}\quad -1-\ell < z<1-\ell\, , \\[2mm]
        1 &\text{for}\quad 1-\ell <z <1+\ell\, .
    \end{cases}
\end{align}

Since $f_{k,\ell,\nu}(z)$ is symmetric about $z=0$, for simplicity, we consider the case $z>0$. Below, we consider the cases $\ell<1$ and $\ell >1$ separately. 

\subsection{$\ell<1$}

In this case $w_- = z-\ell$,  and $w_+ = z+\ell$ for $z\in [0,1-\ell]$ and $w_+=1$ for $z\in[1-\ell, 1+\ell]$. It is then convenient to make a change of variable $(z-w)/\ell =y$ in Eq.~\eqref{eq:rst2-dich}, which becomes
\begin{equation}
    f_{k,\ell,\nu}(z) = A_{\gamma_k+1} A_\nu \int_{-1}^1 (1-y^2)^{\nu-1}\, \left[1-(z-\ell y)^2\right]^{\gamma_k}\,dy ,
       \label{eq:rst2-dich1a}
\end{equation}
for $z\in [0,1-\ell]$, and 
\begin{equation}
    f_{k,\ell,\nu}(z) = A_{\gamma_k+1} A_\nu \int_{(z-1)/\ell}^1 (1-y^2)^{\nu-1}\, \left[1-(z-\ell y)^2\right]^{\gamma_k}\, dy,
       \label{eq:rst2-dich1b}
\end{equation}
for $z\in [1-\ell, 1+\ell]$. Let us now analyze the curvature of $f_{k,\ell,\nu}(z)$ near $z=0$. Taking a second derivative of Eq.~\eqref{eq:rst2-dich1a} with respect to $z$ and then performing the integral over $y$ with $z=0$, we get
\begin{align}
 f_{k,\ell,\nu}''(0)  = - 4\gamma_k\,A_{\gamma_k+1} A_\nu\,  &\int_0^1   (1-y^2)^{\nu-1}\, (1-\ell^2y^2)^{\gamma_k-2}\, \notag\\
 &\times \left[1+(1-2\gamma_k)\ell^2y^2\right]\, dy\, .
 \label{eq:2f1''}
\end{align}
This can be expressed in terms of hypergeometric function as
\begin{align}
 f_{k,\ell,\nu}''(0)
    = - 2A_{\gamma_k+1} A_\nu \sqrt{\pi}\,\Gamma(\nu)\,\gamma_k\;
       {}_2\tilde{F}_1\!\left(\tfrac{3}{2},1-\gamma_k;\nu+\tfrac{1}{2};\ell^2\right),
    \label{eq:expr-simplified}
\end{align}
where $_2\tilde{F}_1(a,b;c;z)$ is the regularized  hypergeometric function,
\begin{equation}
 _2\tilde{F}_1(a,b;c;z) =\frac{1}{\Gamma(c)}\sum_{n=0}^\infty   \frac{(a)_n\,(b)_n}{(c)_n}\, \frac{z^n}{n!}\, .
 \label{eq:2F1}
\end{equation}

Since the integral in Eq.~\eqref{eq:2f1''} is always positive, the sign of $f_{k,\ell,\nu}''(0)$ is dictated by only $\gamma_k=(k+1)/2$: (a) $ f_{k,\ell,\nu}''(0)<0$ for $k>-1$ (local maximum) and (b) $ f_{k,\ell,\nu}''(0)>0$ for $k<-1$ (local minimum). 

\subsection{$\ell>1$}

In this case, the upper limit of integration in Eq.~\eqref{eq:rst2-dich} is $w_+=1$. On the other hand, $w_-=-1$ for $z\in [0, \ell-1]$ and $w_-=z-\ell$ for $z\in [\ell-1, \ell+1]$. Consequently, Eq.~\eqref{eq:rst2-dich} becomes
\begin{equation}
     f_{k,\ell,\nu}(z)=\frac{A_{\gamma_k+1}\,A_\nu}{\ell}\int_{-1}^{1}
    \Bigl[1-\Bigl(\frac{z-w}{\ell}\Bigr)^2\Bigr]^{\nu-1} \bigl(1-w^2\bigr)^{\gamma_k} dw ,
    \label{eq:rst2-dich2a}   
\end{equation}
for $z\in [0, \ell-1]$, and
\begin{equation}
     f_{k,\ell,\nu}(z)=\frac{A_{\gamma_k+1}\,A_\nu}{\ell}\int_{z-\ell}^{1}
    \Bigl[1-\Bigl(\frac{z-w}{\ell}\Bigr)^2\Bigr]^{\nu-1} \bigl(1-w^2\bigr)^{\gamma_k} dw ,
    \label{eq:rst2-dich2b}   
\end{equation}
for $z\in [\ell-1, \ell+1]$. In this case, the second derivative at $z=0$ can be found as
\begin{align}
   f_{k,\ell,\nu}''(0) = -4 (\nu-1) \frac{A_{\gamma_k+1}\,A_\nu}{\ell^3}\, &\int_0^1 (1-w^2)^{\gamma_k}\, (1-\tfrac{w^2}{\ell^2})^{\nu-3}\, \notag\\ &\times \left[1+(3-2\nu)\tfrac{w^2}{\ell^2}\right]\, dw\, .
   \label{eq:f2''2}
\end{align}

For $0<\nu<2$, the integral in Eq.~\eqref{eq:f2''2} is always positive, and therefore, the sign of $f_{k,\ell,\nu}''(0)$ is dictated only by the sign of the prefactor $\nu-1$. Therefore, for $0<\nu<1$, the density has a local minimum at the origin, whereas for $1<\nu<2$, it has a local maximum. For larger $\nu$, the factor $1+(3-2\nu)w^2/\ell^2$ can become negative. For $k\ge-1$ the integral in Eq.~\eqref{eq:f2''2} nevertheless stays positive, whereas for
$-2<k<-1$ it can become negative and the origin
turns back into a minimum. This is the re-entrant transition of
Fig.~\ref{fig:reentrant} shown for the representative case of $k=-1.8$ and $\ell=2.1$.

%\vskip5in

\bibliography{references}

\begin{thebibliography}{64}%
\makeatletter
\providecommand \@ifxundefined [1]{%
 \@ifx{#1\undefined}
}%
\providecommand \@ifnum [1]{%
 \ifnum #1\expandafter \@firstoftwo
 \else \expandafter \@secondoftwo
 \fi
}%
\providecommand \@ifx [1]{%
 \ifx #1\expandafter \@firstoftwo
 \else \expandafter \@secondoftwo
 \fi
}%
\providecommand \natexlab [1]{#1}%
\providecommand \enquote  [1]{``#1''}%
\providecommand \bibnamefont  [1]{#1}%
\providecommand \bibfnamefont [1]{#1}%
\providecommand \citenamefont [1]{#1}%
\providecommand \href@noop [0]{\@secondoftwo}%
\providecommand \href [0]{\begingroup \@sanitize@url \@href}%
\providecommand \@href[1]{\@@startlink{#1}\@@href}%
\providecommand \@@href[1]{\endgroup#1\@@endlink}%
\providecommand \@sanitize@url [0]{\catcode `\\12\catcode `\$12\catcode
  `\&12\catcode `\#12\catcode `\^12\catcode `\_12\catcode `\%12\relax}%
\providecommand \@@startlink[1]{}%
\providecommand \@@endlink[0]{}%
\providecommand \url  [0]{\begingroup\@sanitize@url \@url }%
\providecommand \@url [1]{\endgroup\@href {#1}{\urlprefix }}%
\providecommand \urlprefix  [0]{URL }%
\providecommand \Eprint [0]{\href }%
\providecommand \doibase [0]{https://doi.org/}%
\providecommand \selectlanguage [0]{\@gobble}%
\providecommand \bibinfo  [0]{\@secondoftwo}%
\providecommand \bibfield  [0]{\@secondoftwo}%
\providecommand \translation [1]{[#1]}%
\providecommand \BibitemOpen [0]{}%
\providecommand \bibitemStop [0]{}%
\providecommand \bibitemNoStop [0]{.\EOS\space}%
\providecommand \EOS [0]{\spacefactor3000\relax}%
\providecommand \BibitemShut  [1]{\csname bibitem#1\endcsname}%
\let\auto@bib@innerbib\@empty
%</preamble>
\bibitem [{\citenamefont {Sabhapandit}\ and\ \citenamefont
  {Majumdar}(2024)}]{SM2024}%
  \BibitemOpen
  \bibfield  {author} {\bibinfo {author} {\bibfnamefont {S.}~\bibnamefont
  {Sabhapandit}}\ and\ \bibinfo {author} {\bibfnamefont {S.~N.}\ \bibnamefont
  {Majumdar}},\ }\bibfield  {title} {\bibinfo {title} {Noninteracting particles
  in a harmonic trap with a stochastically driven center},\ }\href
  {https://doi.org/10.1088/1751-8121/ad6651} {\bibfield  {journal} {\bibinfo
  {journal} {J. Phys. A: Math. Theor.}\ }\textbf {\bibinfo {volume} {57}},\
  \bibinfo {pages} {335003} (\bibinfo {year} {2024})}\BibitemShut {NoStop}%
\bibitem [{\citenamefont {Majumdar}\ and\ \citenamefont
  {Schehr}(2026)}]{MS2026}%
  \BibitemOpen
  \bibfield  {author} {\bibinfo {author} {\bibfnamefont {S.~N.}\ \bibnamefont
  {Majumdar}}\ and\ \bibinfo {author} {\bibfnamefont {G.}~\bibnamefont
  {Schehr}},\ }\bibfield  {title} {\bibinfo {title} {Dynamically emergent
  correlations},\ }\href {https://doi.org/10.1209/0295-5075/ae6a1e} {\bibfield
  {journal} {\bibinfo  {journal} {Europhys. Lett.}\ }\textbf {\bibinfo {volume}
  {155}},\ \bibinfo {pages} {11001} (\bibinfo {year} {2026})}\BibitemShut
  {NoStop}%
\bibitem [{\citenamefont {Biroli}\ \emph {et~al.}(2023)\citenamefont {Biroli},
  \citenamefont {Larralde}, \citenamefont {Majumdar},\ and\ \citenamefont
  {Schehr}}]{BLM2023}%
  \BibitemOpen
  \bibfield  {author} {\bibinfo {author} {\bibfnamefont {M.}~\bibnamefont
  {Biroli}}, \bibinfo {author} {\bibfnamefont {H.}~\bibnamefont {Larralde}},
  \bibinfo {author} {\bibfnamefont {S.~N.}\ \bibnamefont {Majumdar}},\ and\
  \bibinfo {author} {\bibfnamefont {G.}~\bibnamefont {Schehr}},\ }\bibfield
  {title} {\bibinfo {title} {Extreme statistics and spacing distribution in a
  {Brownian} gas correlated by resetting},\ }\href
  {https://doi.org/10.1103/PhysRevLett.130.207101} {\bibfield  {journal}
  {\bibinfo  {journal} {Phys. Rev. Lett.}\ }\textbf {\bibinfo {volume} {130}},\
  \bibinfo {pages} {207101} (\bibinfo {year} {2023})}\BibitemShut {NoStop}%
\bibitem [{\citenamefont {Biroli}\ \emph
  {et~al.}(2024{\natexlab{a}})\citenamefont {Biroli}, \citenamefont {Larralde},
  \citenamefont {Majumdar},\ and\ \citenamefont {Schehr}}]{BLM2024}%
  \BibitemOpen
  \bibfield  {author} {\bibinfo {author} {\bibfnamefont {M.}~\bibnamefont
  {Biroli}}, \bibinfo {author} {\bibfnamefont {H.}~\bibnamefont {Larralde}},
  \bibinfo {author} {\bibfnamefont {S.~N.}\ \bibnamefont {Majumdar}},\ and\
  \bibinfo {author} {\bibfnamefont {G.}~\bibnamefont {Schehr}},\ }\bibfield
  {title} {\bibinfo {title} {Exact extreme, order, and sum statistics in a
  class of strongly correlated systems},\ }\href
  {https://doi.org/10.1103/PhysRevE.109.014101} {\bibfield  {journal} {\bibinfo
   {journal} {Phys. Rev. E}\ }\textbf {\bibinfo {volume} {109}},\ \bibinfo
  {pages} {014101} (\bibinfo {year} {2024}{\natexlab{a}})}\BibitemShut
  {NoStop}%
\bibitem [{\citenamefont {Biroli}\ \emph
  {et~al.}(2024{\natexlab{b}})\citenamefont {Biroli}, \citenamefont {Kulkarni},
  \citenamefont {Majumdar},\ and\ \citenamefont {Schehr}}]{BKM2024}%
  \BibitemOpen
  \bibfield  {author} {\bibinfo {author} {\bibfnamefont {M.}~\bibnamefont
  {Biroli}}, \bibinfo {author} {\bibfnamefont {M.}~\bibnamefont {Kulkarni}},
  \bibinfo {author} {\bibfnamefont {S.~N.}\ \bibnamefont {Majumdar}},\ and\
  \bibinfo {author} {\bibfnamefont {G.}~\bibnamefont {Schehr}},\ }\bibfield
  {title} {\bibinfo {title} {Dynamically emergent correlations between
  particles in a switching harmonic trap},\ }\href
  {https://doi.org/10.1103/PhysRevE.109.L032106} {\bibfield  {journal}
  {\bibinfo  {journal} {Phys. Rev. E}\ }\textbf {\bibinfo {volume} {109}},\
  \bibinfo {pages} {L032106} (\bibinfo {year}
  {2024}{\natexlab{b}})}\BibitemShut {NoStop}%
\bibitem [{\citenamefont {Mesquita}\ \emph {et~al.}(2025)\citenamefont
  {Mesquita}, \citenamefont {Majumdar},\ and\ \citenamefont
  {Sabhapandit}}]{MMS2025}%
  \BibitemOpen
  \bibfield  {author} {\bibinfo {author} {\bibfnamefont {N.}~\bibnamefont
  {Mesquita}}, \bibinfo {author} {\bibfnamefont {S.~N.}\ \bibnamefont
  {Majumdar}},\ and\ \bibinfo {author} {\bibfnamefont {S.}~\bibnamefont
  {Sabhapandit}},\ }\bibfield  {title} {\bibinfo {title} {Dynamically emergent
  correlations in a {Brownian} gas with diffusing diffusivity},\ }\href
  {https://doi.org/10.1088/1742-5468/ae0ac8} {\bibfield  {journal} {\bibinfo
  {journal} {J. Stat. Mech.}\ }\textbf {\bibinfo {volume} {2025}},\ \bibinfo
  {pages} {103207} (\bibinfo {year} {2025})}\BibitemShut {NoStop}%
\bibitem [{\citenamefont {Kulkarni}\ \emph {et~al.}(2025)\citenamefont
  {Kulkarni}, \citenamefont {Majumdar},\ and\ \citenamefont
  {Sabhapandit}}]{KMS2025}%
  \BibitemOpen
  \bibfield  {author} {\bibinfo {author} {\bibfnamefont {M.}~\bibnamefont
  {Kulkarni}}, \bibinfo {author} {\bibfnamefont {S.~N.}\ \bibnamefont
  {Majumdar}},\ and\ \bibinfo {author} {\bibfnamefont {S.}~\bibnamefont
  {Sabhapandit}},\ }\bibfield  {title} {\bibinfo {title} {Dynamically emergent
  correlations in bosons via quantum resetting},\ }\href
  {https://doi.org/10.1088/1751-8121/adb6db} {\bibfield  {journal} {\bibinfo
  {journal} {J. Phys. A: Math. Theor.}\ }\textbf {\bibinfo {volume} {58}},\
  \bibinfo {pages} {105003} (\bibinfo {year} {2025})}\BibitemShut {NoStop}%
\bibitem [{\citenamefont {de~Mauro}\ \emph {et~al.}(2026)\citenamefont
  {de~Mauro}, \citenamefont {Majumdar},\ and\ \citenamefont
  {Schehr}}]{dMS2026}%
  \BibitemOpen
  \bibfield  {author} {\bibinfo {author} {\bibfnamefont {G.}~\bibnamefont
  {de~Mauro}}, \bibinfo {author} {\bibfnamefont {S.~N.}\ \bibnamefont
  {Majumdar}},\ and\ \bibinfo {author} {\bibfnamefont {G.}~\bibnamefont
  {Schehr}},\ }\bibfield  {title} {\bibinfo {title} {Tuning the strength of
  emergent correlations in a {Brownian} gas via batch resetting},\ }\href
  {https://doi.org/10.1209/0295-5075/ae8b58} {\bibfield  {journal} {\bibinfo
  {journal} {Europhys. Lett.}\ }\textbf {\bibinfo {volume} {155}},\ \bibinfo
  {pages} {61002} (\bibinfo {year} {2026})}\BibitemShut {NoStop}%
\bibitem [{\citenamefont {Biroli}\ \emph {et~al.}(2025)\citenamefont {Biroli},
  \citenamefont {Majumdar},\ and\ \citenamefont {Schehr}}]{BMS2025}%
  \BibitemOpen
  \bibfield  {author} {\bibinfo {author} {\bibfnamefont {M.}~\bibnamefont
  {Biroli}}, \bibinfo {author} {\bibfnamefont {S.~N.}\ \bibnamefont
  {Majumdar}},\ and\ \bibinfo {author} {\bibfnamefont {G.}~\bibnamefont
  {Schehr}},\ }\bibfield  {title} {\bibinfo {title} {Resetting dyson {Brownian}
  motion},\ }\href {https://doi.org/10.1103/d29k-kmcs} {\bibfield  {journal}
  {\bibinfo  {journal} {Phys. Rev. E}\ }\textbf {\bibinfo {volume} {112}},\
  \bibinfo {pages} {014101} (\bibinfo {year} {2025})}\BibitemShut {NoStop}%
\bibitem [{\citenamefont {Akemann}\ \emph {et~al.}(2026)\citenamefont
  {Akemann}, \citenamefont {Majumdar},\ and\ \citenamefont
  {P{\"a}{\ss}ler}}]{AMP2026}%
  \BibitemOpen
  \bibfield  {author} {\bibinfo {author} {\bibfnamefont {G.}~\bibnamefont
  {Akemann}}, \bibinfo {author} {\bibfnamefont {S.~N.}\ \bibnamefont
  {Majumdar}},\ and\ \bibinfo {author} {\bibfnamefont {P.}~\bibnamefont
  {P{\"a}{\ss}ler}},\ }\bibfield  {title} {\bibinfo {title} {A tridiagonal
  matrix-valued process with stochastic resetting for arbitrary {Dyson} index
  {$\beta>0$}},\ }\href {https://arxiv.org/abs/2605.26945} {\  (\bibinfo {year}
  {2026})},\ \Eprint {https://arxiv.org/abs/2605.26945} {arXiv:2605.26945
  [cond-mat.stat-mech]} \BibitemShut {NoStop}%
\bibitem [{\citenamefont {Mesquita}\ \emph {et~al.}(2026)\citenamefont
  {Mesquita}, \citenamefont {Kulkarni}, \citenamefont {Majumdar},\ and\
  \citenamefont {Sabhapandit}}]{MKM2026}%
  \BibitemOpen
  \bibfield  {author} {\bibinfo {author} {\bibfnamefont {N.}~\bibnamefont
  {Mesquita}}, \bibinfo {author} {\bibfnamefont {M.}~\bibnamefont {Kulkarni}},
  \bibinfo {author} {\bibfnamefont {S.~N.}\ \bibnamefont {Majumdar}},\ and\
  \bibinfo {author} {\bibfnamefont {S.}~\bibnamefont {Sabhapandit}},\
  }\bibfield  {title} {\bibinfo {title} {Weakly interacting {Bose-Einstein}
  condensate with stochastic resetting},\ }\href
  {https://arxiv.org/abs/2609.37110} {\  (\bibinfo {year} {2026})},\ \Eprint
  {https://arxiv.org/abs/2609.37110} {arXiv:2609.37110 [cond-mat.stat-mech]}
  \BibitemShut {NoStop}%
\bibitem [{\citenamefont {Riesz}(1938)}]{Riesz1938}%
  \BibitemOpen
  \bibfield  {author} {\bibinfo {author} {\bibfnamefont {M.}~\bibnamefont
  {Riesz}},\ }\bibfield  {title} {\bibinfo {title} {Int\'egrales de
  {Riemann--Liouville} et potentiels},\ }\href@noop {} {\bibfield  {journal}
  {\bibinfo  {journal} {Acta Sci. Math. (Szeged)}\ }\textbf {\bibinfo {volume}
  {9}},\ \bibinfo {pages} {1} (\bibinfo {year} {1938})}\BibitemShut {NoStop}%
\bibitem [{\citenamefont {Serfaty}(2024)}]{Serfaty2024}%
  \BibitemOpen
  \bibfield  {author} {\bibinfo {author} {\bibfnamefont {S.}~\bibnamefont
  {Serfaty}},\ }\href {https://arxiv.org/abs/2407.21194} {\bibinfo {title}
  {{Lectures on Coulomb and Riesz gases}}} (\bibinfo {year} {2024}),\ \Eprint
  {https://arxiv.org/abs/2407.21194} {arXiv:2407.21194 [math-ph]} \BibitemShut
  {NoStop}%
\bibitem [{\citenamefont {Agarwal}\ \emph {et~al.}(2019)\citenamefont
  {Agarwal}, \citenamefont {Dhar}, \citenamefont {Kulkarni}, \citenamefont
  {Kundu}, \citenamefont {Majumdar}, \citenamefont {Mukamel},\ and\
  \citenamefont {Schehr}}]{ADK2019}%
  \BibitemOpen
  \bibfield  {author} {\bibinfo {author} {\bibfnamefont {S.}~\bibnamefont
  {Agarwal}}, \bibinfo {author} {\bibfnamefont {A.}~\bibnamefont {Dhar}},
  \bibinfo {author} {\bibfnamefont {M.}~\bibnamefont {Kulkarni}}, \bibinfo
  {author} {\bibfnamefont {A.}~\bibnamefont {Kundu}}, \bibinfo {author}
  {\bibfnamefont {S.~N.}\ \bibnamefont {Majumdar}}, \bibinfo {author}
  {\bibfnamefont {D.}~\bibnamefont {Mukamel}},\ and\ \bibinfo {author}
  {\bibfnamefont {G.}~\bibnamefont {Schehr}},\ }\bibfield  {title} {\bibinfo
  {title} {{Harmonically Confined Particles with Long-Range Repulsive
  Interactions}},\ }\href {https://doi.org/10.1103/PhysRevLett.123.100603}
  {\bibfield  {journal} {\bibinfo  {journal} {Phys. Rev. Lett.}\ }\textbf
  {\bibinfo {volume} {123}},\ \bibinfo {pages} {100603} (\bibinfo {year}
  {2019})}\BibitemShut {NoStop}%
\bibitem [{\citenamefont {Enzer}\ \emph {et~al.}(2000)\citenamefont {Enzer},
  \citenamefont {Schauer}, \citenamefont {Gomez}, \citenamefont {Gulley},
  \citenamefont {Holzscheiter}, \citenamefont {Kwiat}, \citenamefont
  {Lamoreaux}, \citenamefont {Peterson}, \citenamefont {Sandberg},
  \citenamefont {Tupa}, \citenamefont {White}, \citenamefont {Hughes},\ and\
  \citenamefont {James}}]{ESG2000}%
  \BibitemOpen
  \bibfield  {author} {\bibinfo {author} {\bibfnamefont {D.~G.}\ \bibnamefont
  {Enzer}}, \bibinfo {author} {\bibfnamefont {M.~M.}\ \bibnamefont {Schauer}},
  \bibinfo {author} {\bibfnamefont {J.~J.}\ \bibnamefont {Gomez}}, \bibinfo
  {author} {\bibfnamefont {M.~S.}\ \bibnamefont {Gulley}}, \bibinfo {author}
  {\bibfnamefont {M.~H.}\ \bibnamefont {Holzscheiter}}, \bibinfo {author}
  {\bibfnamefont {P.~G.}\ \bibnamefont {Kwiat}}, \bibinfo {author}
  {\bibfnamefont {S.~K.}\ \bibnamefont {Lamoreaux}}, \bibinfo {author}
  {\bibfnamefont {C.~G.}\ \bibnamefont {Peterson}}, \bibinfo {author}
  {\bibfnamefont {V.~D.}\ \bibnamefont {Sandberg}}, \bibinfo {author}
  {\bibfnamefont {D.}~\bibnamefont {Tupa}}, \bibinfo {author} {\bibfnamefont
  {A.~G.}\ \bibnamefont {White}}, \bibinfo {author} {\bibfnamefont {R.~J.}\
  \bibnamefont {Hughes}},\ and\ \bibinfo {author} {\bibfnamefont {D.~F.~V.}\
  \bibnamefont {James}},\ }\bibfield  {title} {\bibinfo {title} {Observation of
  power-law scaling for phase transitions in linear trapped ion crystals},\
  }\href {https://doi.org/10.1103/PhysRevLett.85.2466} {\bibfield  {journal}
  {\bibinfo  {journal} {Phys. Rev. Lett.}\ }\textbf {\bibinfo {volume} {85}},\
  \bibinfo {pages} {2466} (\bibinfo {year} {2000})}\BibitemShut {NoStop}%
\bibitem [{\citenamefont {Schmidt}\ \emph {et~al.}(2018)\citenamefont
  {Schmidt}, \citenamefont {Lambrecht}, \citenamefont {Weckesser},
  \citenamefont {Debatin}, \citenamefont {Karpa},\ and\ \citenamefont
  {Schaetz}}]{SLW2018}%
  \BibitemOpen
  \bibfield  {author} {\bibinfo {author} {\bibfnamefont {J.}~\bibnamefont
  {Schmidt}}, \bibinfo {author} {\bibfnamefont {A.}~\bibnamefont {Lambrecht}},
  \bibinfo {author} {\bibfnamefont {P.}~\bibnamefont {Weckesser}}, \bibinfo
  {author} {\bibfnamefont {M.}~\bibnamefont {Debatin}}, \bibinfo {author}
  {\bibfnamefont {L.}~\bibnamefont {Karpa}},\ and\ \bibinfo {author}
  {\bibfnamefont {T.}~\bibnamefont {Schaetz}},\ }\bibfield  {title} {\bibinfo
  {title} {Optical trapping of ion coulomb crystals},\ }\href
  {https://doi.org/10.1103/PhysRevX.8.021028} {\bibfield  {journal} {\bibinfo
  {journal} {Phys. Rev. X}\ }\textbf {\bibinfo {volume} {8}},\ \bibinfo {pages}
  {021028} (\bibinfo {year} {2018})}\BibitemShut {NoStop}%
\bibitem [{\citenamefont {Ayyadevara}\ \emph {et~al.}(2026)\citenamefont
  {Ayyadevara}, \citenamefont {Prakash}, \citenamefont {Dutta}, \citenamefont
  {Paramekanti},\ and\ \citenamefont {Rangwala}}]{AAD2026}%
  \BibitemOpen
  \bibfield  {author} {\bibinfo {author} {\bibfnamefont {A.}~\bibnamefont
  {Ayyadevara}}, \bibinfo {author} {\bibfnamefont {A.}~\bibnamefont {Prakash}},
  \bibinfo {author} {\bibfnamefont {S.}~\bibnamefont {Dutta}}, \bibinfo
  {author} {\bibfnamefont {A.}~\bibnamefont {Paramekanti}},\ and\ \bibinfo
  {author} {\bibfnamefont {S.~A.}\ \bibnamefont {Rangwala}},\ }\bibfield
  {title} {\bibinfo {title} {{Symmetry-Controlled Thermal Activation in
  Pyramidal Coulomb Clusters: Testing Kramers-Langer Theory}},\ }\href
  {https://doi.org/10.1103/xsdn-srjd} {\bibfield  {journal} {\bibinfo
  {journal} {Phys. Rev. Lett.}\ }\textbf {\bibinfo {volume} {137}},\ \bibinfo
  {pages} {023002} (\bibinfo {year} {2026})}\BibitemShut {NoStop}%
\bibitem [{\citenamefont {Morigi}\ \emph {et~al.}(2026)\citenamefont {Morigi},
  \citenamefont {Bollinger}, \citenamefont {Drewsen}, \citenamefont
  {Podolsky},\ and\ \citenamefont {Shimshoni}}]{MBD2026}%
  \BibitemOpen
  \bibfield  {author} {\bibinfo {author} {\bibfnamefont {G.}~\bibnamefont
  {Morigi}}, \bibinfo {author} {\bibfnamefont {J.}~\bibnamefont {Bollinger}},
  \bibinfo {author} {\bibfnamefont {M.}~\bibnamefont {Drewsen}}, \bibinfo
  {author} {\bibfnamefont {D.}~\bibnamefont {Podolsky}},\ and\ \bibinfo
  {author} {\bibfnamefont {E.}~\bibnamefont {Shimshoni}},\ }\bibfield  {title}
  {\bibinfo {title} {{Ion Coulomb} crystals: An exotic form of condensed
  matter},\ }\href {https://doi.org/10.1103/tn8k-r4w8} {\bibfield  {journal}
  {\bibinfo  {journal} {Rev. Mod. Phys.}\ }\textbf {\bibinfo {volume} {98}},\
  \bibinfo {pages} {035001} (\bibinfo {year} {2026})}\BibitemShut {NoStop}%
\bibitem [{\citenamefont {Chalony}\ \emph {et~al.}(2013)\citenamefont
  {Chalony}, \citenamefont {Barr\'e}, \citenamefont {Marcos}, \citenamefont
  {Olivetti},\ and\ \citenamefont {Wilkowski}}]{CBM2013}%
  \BibitemOpen
  \bibfield  {author} {\bibinfo {author} {\bibfnamefont {M.}~\bibnamefont
  {Chalony}}, \bibinfo {author} {\bibfnamefont {J.}~\bibnamefont {Barr\'e}},
  \bibinfo {author} {\bibfnamefont {B.}~\bibnamefont {Marcos}}, \bibinfo
  {author} {\bibfnamefont {A.}~\bibnamefont {Olivetti}},\ and\ \bibinfo
  {author} {\bibfnamefont {D.}~\bibnamefont {Wilkowski}},\ }\bibfield  {title}
  {\bibinfo {title} {Long-range one-dimensional gravitational-like interaction
  in a neutral atomic cold gas},\ }\href
  {https://doi.org/10.1103/PhysRevA.87.013401} {\bibfield  {journal} {\bibinfo
  {journal} {Phys. Rev. A}\ }\textbf {\bibinfo {volume} {87}},\ \bibinfo
  {pages} {013401} (\bibinfo {year} {2013})}\BibitemShut {NoStop}%
\bibitem [{\citenamefont {Zhang}\ \emph {et~al.}(2017)\citenamefont {Zhang},
  \citenamefont {Pagano}, \citenamefont {Hess}, \citenamefont {Kyprianidis},
  \citenamefont {Becker}, \citenamefont {Kaplan}, \citenamefont {Gorshkov},
  \citenamefont {Gong},\ and\ \citenamefont {Monroe}}]{ZPH2017}%
  \BibitemOpen
  \bibfield  {author} {\bibinfo {author} {\bibfnamefont {J.}~\bibnamefont
  {Zhang}}, \bibinfo {author} {\bibfnamefont {G.}~\bibnamefont {Pagano}},
  \bibinfo {author} {\bibfnamefont {P.~W.}\ \bibnamefont {Hess}}, \bibinfo
  {author} {\bibfnamefont {A.}~\bibnamefont {Kyprianidis}}, \bibinfo {author}
  {\bibfnamefont {P.}~\bibnamefont {Becker}}, \bibinfo {author} {\bibfnamefont
  {H.}~\bibnamefont {Kaplan}}, \bibinfo {author} {\bibfnamefont {A.~V.}\
  \bibnamefont {Gorshkov}}, \bibinfo {author} {\bibfnamefont {Z.-X.}\
  \bibnamefont {Gong}},\ and\ \bibinfo {author} {\bibfnamefont
  {C.}~\bibnamefont {Monroe}},\ }\bibfield  {title} {\bibinfo {title}
  {Observation of a many-body dynamical phase transition with a 53-qubit
  quantum simulator},\ }\href {https://doi.org/10.1038/nature24654} {\bibfield
  {journal} {\bibinfo  {journal} {Nature}\ }\textbf {\bibinfo {volume} {551}},\
  \bibinfo {pages} {601–604} (\bibinfo {year} {2017})}\BibitemShut {NoStop}%
\bibitem [{\citenamefont {Raizen}\ \emph {et~al.}(1992)\citenamefont {Raizen},
  \citenamefont {Gilligan}, \citenamefont {Bergquist}, \citenamefont {Itano},\
  and\ \citenamefont {Wineland}}]{raizen1992}%
  \BibitemOpen
  \bibfield  {author} {\bibinfo {author} {\bibfnamefont {M.~G.}\ \bibnamefont
  {Raizen}}, \bibinfo {author} {\bibfnamefont {J.~M.}\ \bibnamefont
  {Gilligan}}, \bibinfo {author} {\bibfnamefont {J.~C.}\ \bibnamefont
  {Bergquist}}, \bibinfo {author} {\bibfnamefont {W.~M.}\ \bibnamefont
  {Itano}},\ and\ \bibinfo {author} {\bibfnamefont {D.~J.}\ \bibnamefont
  {Wineland}},\ }\bibfield  {title} {\bibinfo {title} {Ionic crystals in a
  linear {P}aul trap},\ }\href {https://doi.org/10.1103/PhysRevA.45.6493}
  {\bibfield  {journal} {\bibinfo  {journal} {Phys. Rev. A}\ }\textbf {\bibinfo
  {volume} {45}},\ \bibinfo {pages} {6493} (\bibinfo {year}
  {1992})}\BibitemShut {NoStop}%
\bibitem [{\citenamefont {Kamsap}\ \emph {et~al.}(2017)\citenamefont {Kamsap},
  \citenamefont {Champenois}, \citenamefont {Pedregosa-Gutierrez},
  \citenamefont {Mahler}, \citenamefont {Houssin},\ and\ \citenamefont
  {Knoop}}]{KCP2017}%
  \BibitemOpen
  \bibfield  {author} {\bibinfo {author} {\bibfnamefont {M.~R.}\ \bibnamefont
  {Kamsap}}, \bibinfo {author} {\bibfnamefont {C.}~\bibnamefont {Champenois}},
  \bibinfo {author} {\bibfnamefont {J.}~\bibnamefont {Pedregosa-Gutierrez}},
  \bibinfo {author} {\bibfnamefont {S.}~\bibnamefont {Mahler}}, \bibinfo
  {author} {\bibfnamefont {M.}~\bibnamefont {Houssin}},\ and\ \bibinfo {author}
  {\bibfnamefont {M.}~\bibnamefont {Knoop}},\ }\bibfield  {title} {\bibinfo
  {title} {Experimental demonstration of an efficient number diagnostic for
  long ion chains},\ }\href {https://doi.org/10.1103/PhysRevA.95.013413}
  {\bibfield  {journal} {\bibinfo  {journal} {Phys. Rev. A}\ }\textbf {\bibinfo
  {volume} {95}},\ \bibinfo {pages} {013413} (\bibinfo {year}
  {2017})}\BibitemShut {NoStop}%
\bibitem [{\citenamefont {Morigi}\ and\ \citenamefont
  {Fishman}(2004)}]{MF2004}%
  \BibitemOpen
  \bibfield  {author} {\bibinfo {author} {\bibfnamefont {G.}~\bibnamefont
  {Morigi}}\ and\ \bibinfo {author} {\bibfnamefont {S.}~\bibnamefont
  {Fishman}},\ }\bibfield  {title} {\bibinfo {title} {Dynamics of an ion chain
  in a harmonic potential},\ }\href
  {https://doi.org/10.1103/PhysRevE.70.066141} {\bibfield  {journal} {\bibinfo
  {journal} {Phys. Rev. E}\ }\textbf {\bibinfo {volume} {70}},\ \bibinfo
  {pages} {066141} (\bibinfo {year} {2004})}\BibitemShut {NoStop}%
\bibitem [{\citenamefont {Tang}\ \emph {et~al.}(2018)\citenamefont {Tang},
  \citenamefont {Kao}, \citenamefont {Li}, \citenamefont {Seo}, \citenamefont
  {Mallayya}, \citenamefont {Rigol}, \citenamefont {Gopalakrishnan},\ and\
  \citenamefont {Lev}}]{tang2018}%
  \BibitemOpen
  \bibfield  {author} {\bibinfo {author} {\bibfnamefont {Y.}~\bibnamefont
  {Tang}}, \bibinfo {author} {\bibfnamefont {W.}~\bibnamefont {Kao}}, \bibinfo
  {author} {\bibfnamefont {K.-Y.}\ \bibnamefont {Li}}, \bibinfo {author}
  {\bibfnamefont {S.}~\bibnamefont {Seo}}, \bibinfo {author} {\bibfnamefont
  {K.}~\bibnamefont {Mallayya}}, \bibinfo {author} {\bibfnamefont
  {M.}~\bibnamefont {Rigol}}, \bibinfo {author} {\bibfnamefont
  {S.}~\bibnamefont {Gopalakrishnan}},\ and\ \bibinfo {author} {\bibfnamefont
  {B.~L.}\ \bibnamefont {Lev}},\ }\bibfield  {title} {\bibinfo {title}
  {Thermalization near integrability in a dipolar quantum {N}ewton's cradle},\
  }\href {https://doi.org/10.1103/PhysRevX.8.021030} {\bibfield  {journal}
  {\bibinfo  {journal} {Phys. Rev. X}\ }\textbf {\bibinfo {volume} {8}},\
  \bibinfo {pages} {021030} (\bibinfo {year} {2018})}\BibitemShut {NoStop}%
\bibitem [{\citenamefont {Kao}\ \emph {et~al.}(2021)\citenamefont {Kao},
  \citenamefont {Li}, \citenamefont {Lin}, \citenamefont {Gopalakrishnan},\
  and\ \citenamefont {Lev}}]{kao2021}%
  \BibitemOpen
  \bibfield  {author} {\bibinfo {author} {\bibfnamefont {W.}~\bibnamefont
  {Kao}}, \bibinfo {author} {\bibfnamefont {K.-Y.}\ \bibnamefont {Li}},
  \bibinfo {author} {\bibfnamefont {K.-Y.}\ \bibnamefont {Lin}}, \bibinfo
  {author} {\bibfnamefont {S.}~\bibnamefont {Gopalakrishnan}},\ and\ \bibinfo
  {author} {\bibfnamefont {B.~L.}\ \bibnamefont {Lev}},\ }\bibfield  {title}
  {\bibinfo {title} {Topological pumping of a {1D} dipolar gas into strongly
  correlated prethermal states},\ }\href
  {https://doi.org/10.1126/science.abb4928} {\bibfield  {journal} {\bibinfo
  {journal} {Science}\ }\textbf {\bibinfo {volume} {371}},\ \bibinfo {pages}
  {296} (\bibinfo {year} {2021})}\BibitemShut {NoStop}%
\bibitem [{\citenamefont {Dyson}(1962)}]{Dyson1962}%
  \BibitemOpen
  \bibfield  {author} {\bibinfo {author} {\bibfnamefont {F.~J.}\ \bibnamefont
  {Dyson}},\ }\bibfield  {title} {\bibinfo {title} {{A {Brownian}‐Motion
  Model for the Eigenvalues of a Random Matrix}},\ }\href
  {https://doi.org/10.1063/1.1703862} {\bibfield  {journal} {\bibinfo
  {journal} {J. Math. Phys.}\ }\textbf {\bibinfo {volume} {3}},\ \bibinfo
  {pages} {1191} (\bibinfo {year} {1962})}\BibitemShut {NoStop}%
\bibitem [{\citenamefont {Forrester}(2010)}]{Forrester2010}%
  \BibitemOpen
  \bibfield  {author} {\bibinfo {author} {\bibfnamefont {P.~J.}\ \bibnamefont
  {Forrester}},\ }\href@noop {} {\emph {\bibinfo {title} {Log-gases and random
  matrices (LMS-34)}}}\ (\bibinfo  {publisher} {Princeton University Press},\
  \bibinfo {year} {2010})\BibitemShut {NoStop}%
\bibitem [{\citenamefont {Lenard}(1961)}]{Lenard1961}%
  \BibitemOpen
  \bibfield  {author} {\bibinfo {author} {\bibfnamefont {A.}~\bibnamefont
  {Lenard}},\ }\bibfield  {title} {\bibinfo {title} {{Exact Statistical
  Mechanics of a One‐Dimensional System with {Coulomb} Forces}},\ }\href
  {https://doi.org/10.1063/1.1703757} {\bibfield  {journal} {\bibinfo
  {journal} {J. Math. Phys.}\ }\textbf {\bibinfo {volume} {2}},\ \bibinfo
  {pages} {682} (\bibinfo {year} {1961})}\BibitemShut {NoStop}%
\bibitem [{\citenamefont {Prager}(1962)}]{Prager1962}%
  \BibitemOpen
  \bibfield  {author} {\bibinfo {author} {\bibfnamefont {S.}~\bibnamefont
  {Prager}},\ }\bibinfo {title} {{The One-Dimensional Plasma}},\ in\ \href
  {https://doi.org/https://doi.org/10.1002/9780470143506.ch5} {\emph {\bibinfo
  {booktitle} {Adv. Chem. Phys.}}},\ Vol.~\bibinfo {volume} {4}\ (\bibinfo
  {publisher} {John Wiley \& Sons, Ltd},\ \bibinfo {year} {1962})\ pp.\
  \bibinfo {pages} {201--224}\BibitemShut {NoStop}%
\bibitem [{\citenamefont {Baxter}(1963)}]{Baxter1963}%
  \BibitemOpen
  \bibfield  {author} {\bibinfo {author} {\bibfnamefont {R.~J.}\ \bibnamefont
  {Baxter}},\ }\bibfield  {title} {\bibinfo {title} {Statistical mechanics of a
  one-dimensional {Coulomb} system with a uniform charge background},\ }\href
  {https://doi.org/10.1017/s0305004100003790} {\bibfield  {journal} {\bibinfo
  {journal} {Math. Proc. Cambridge Philos. Soc.}\ }\textbf {\bibinfo {volume}
  {59}},\ \bibinfo {pages} {779–787} (\bibinfo {year} {1963})}\BibitemShut
  {NoStop}%
\bibitem [{\citenamefont {Calogero}(1969)}]{Calogero1969}%
  \BibitemOpen
  \bibfield  {author} {\bibinfo {author} {\bibfnamefont {F.}~\bibnamefont
  {Calogero}},\ }\bibfield  {title} {\bibinfo {title} {Ground state of a
  one‐dimensional n‐body system},\ }\href
  {https://doi.org/10.1063/1.1664821} {\bibfield  {journal} {\bibinfo
  {journal} {J. Math. Phys.}\ }\textbf {\bibinfo {volume} {10}},\ \bibinfo
  {pages} {2197} (\bibinfo {year} {1969})}\BibitemShut {NoStop}%
\bibitem [{\citenamefont {Calogero}(1971)}]{Calogero1971}%
  \BibitemOpen
  \bibfield  {author} {\bibinfo {author} {\bibfnamefont {F.}~\bibnamefont
  {Calogero}},\ }\bibfield  {title} {\bibinfo {title} {{Solution of the
  One-Dimensional N-Body Problems with Quadratic and/or Inversely Quadratic
  Pair Potentials}},\ }\href {https://doi.org/10.1063/1.1665604} {\bibfield
  {journal} {\bibinfo  {journal} {J. Math. Phys.}\ }\textbf {\bibinfo {volume}
  {12}},\ \bibinfo {pages} {419–436} (\bibinfo {year} {1971})}\BibitemShut
  {NoStop}%
\bibitem [{\citenamefont {Polychronakos}(2006)}]{Alexios2006}%
  \BibitemOpen
  \bibfield  {author} {\bibinfo {author} {\bibfnamefont {A.~P.}\ \bibnamefont
  {Polychronakos}},\ }\bibfield  {title} {\bibinfo {title} {The physics and
  mathematics of {Calogero} particles},\ }\href
  {https://doi.org/10.1088/0305-4470/39/41/S07} {\bibfield  {journal} {\bibinfo
   {journal} {J. Phys. A: Math. Gen.}\ }\textbf {\bibinfo {volume} {39}},\
  \bibinfo {pages} {12793} (\bibinfo {year} {2006})}\BibitemShut {NoStop}%
\bibitem [{\citenamefont {Kulkarni}\ and\ \citenamefont
  {Polychronakos}(2017)}]{KP2017}%
  \BibitemOpen
  \bibfield  {author} {\bibinfo {author} {\bibfnamefont {M.}~\bibnamefont
  {Kulkarni}}\ and\ \bibinfo {author} {\bibfnamefont {A.}~\bibnamefont
  {Polychronakos}},\ }\bibfield  {title} {\bibinfo {title} {Emergence of the
  {Calogero} family of models in external potentials: duality, solitons and
  hydrodynamics},\ }\href {https://doi.org/10.1088/1751-8121/aa8c6b} {\bibfield
   {journal} {\bibinfo  {journal} {J. Phys. A: Math. Theor.}\ }\textbf
  {\bibinfo {volume} {50}},\ \bibinfo {pages} {455202} (\bibinfo {year}
  {2017})}\BibitemShut {NoStop}%
\bibitem [{\citenamefont {Kumar}\ \emph {et~al.}(2020)\citenamefont {Kumar},
  \citenamefont {Kulkarni},\ and\ \citenamefont {Kundu}}]{KKK2020}%
  \BibitemOpen
  \bibfield  {author} {\bibinfo {author} {\bibfnamefont {A.}~\bibnamefont
  {Kumar}}, \bibinfo {author} {\bibfnamefont {M.}~\bibnamefont {Kulkarni}},\
  and\ \bibinfo {author} {\bibfnamefont {A.}~\bibnamefont {Kundu}},\ }\bibfield
   {title} {\bibinfo {title} {Particles confined in arbitrary potentials with a
  class of finite-range repulsive interactions},\ }\href
  {https://doi.org/10.1103/PhysRevE.102.032128} {\bibfield  {journal} {\bibinfo
   {journal} {Phys. Rev. E}\ }\textbf {\bibinfo {volume} {102}},\ \bibinfo
  {pages} {032128} (\bibinfo {year} {2020})}\BibitemShut {NoStop}%
\bibitem [{\citenamefont {{Bhanu Kiran S.}}\ \emph {et~al.}(2021)\citenamefont
  {{Bhanu Kiran S.}}, \citenamefont {Huse},\ and\ \citenamefont
  {Kulkarni}}]{BHK2021}%
  \BibitemOpen
  \bibfield  {author} {\bibinfo {author} {\bibnamefont {{Bhanu Kiran S.}}},
  \bibinfo {author} {\bibfnamefont {D.~A.}\ \bibnamefont {Huse}},\ and\
  \bibinfo {author} {\bibfnamefont {M.}~\bibnamefont {Kulkarni}},\ }\bibfield
  {title} {\bibinfo {title} {Spatiotemporal spread of perturbations in
  power-law models at low temperatures: {Exact} results for classical
  out-of-time-order correlators},\ }\href
  {https://doi.org/10.1103/PhysRevE.104.044117} {\bibfield  {journal} {\bibinfo
   {journal} {Phys. Rev. E}\ }\textbf {\bibinfo {volume} {104}},\ \bibinfo
  {pages} {044117} (\bibinfo {year} {2021})}\BibitemShut {NoStop}%
\bibitem [{\citenamefont {Kethepalli}\ \emph {et~al.}(2021)\citenamefont
  {Kethepalli}, \citenamefont {Kulkarni}, \citenamefont {Kundu}, \citenamefont
  {Majumdar}, \citenamefont {Mukamel},\ and\ \citenamefont {Schehr}}]{KKK2021}%
  \BibitemOpen
  \bibfield  {author} {\bibinfo {author} {\bibfnamefont {J.}~\bibnamefont
  {Kethepalli}}, \bibinfo {author} {\bibfnamefont {M.}~\bibnamefont
  {Kulkarni}}, \bibinfo {author} {\bibfnamefont {A.}~\bibnamefont {Kundu}},
  \bibinfo {author} {\bibfnamefont {S.~N.}\ \bibnamefont {Majumdar}}, \bibinfo
  {author} {\bibfnamefont {D.}~\bibnamefont {Mukamel}},\ and\ \bibinfo {author}
  {\bibfnamefont {G.}~\bibnamefont {Schehr}},\ }\bibfield  {title} {\bibinfo
  {title} {Harmonically confined long-ranged interacting gas in the presence of
  a hard wall},\ }\href {https://doi.org/10.1088/1742-5468/ac2896} {\bibfield
  {journal} {\bibinfo  {journal} {J. Stat. Mech.}\ }\textbf {\bibinfo {volume}
  {2021}},\ \bibinfo {pages} {103209} (\bibinfo {year} {2021})}\BibitemShut
  {NoStop}%
\bibitem [{\citenamefont {Santra}\ \emph {et~al.}(2022)\citenamefont {Santra},
  \citenamefont {Kethepalli}, \citenamefont {Agarwal}, \citenamefont {Dhar},
  \citenamefont {Kulkarni},\ and\ \citenamefont {Kundu}}]{SKA2022}%
  \BibitemOpen
  \bibfield  {author} {\bibinfo {author} {\bibfnamefont {S.}~\bibnamefont
  {Santra}}, \bibinfo {author} {\bibfnamefont {J.}~\bibnamefont {Kethepalli}},
  \bibinfo {author} {\bibfnamefont {S.}~\bibnamefont {Agarwal}}, \bibinfo
  {author} {\bibfnamefont {A.}~\bibnamefont {Dhar}}, \bibinfo {author}
  {\bibfnamefont {M.}~\bibnamefont {Kulkarni}},\ and\ \bibinfo {author}
  {\bibfnamefont {A.}~\bibnamefont {Kundu}},\ }\bibfield  {title} {\bibinfo
  {title} {{Gap Statistics for Confined Particles with Power-Law
  Interactions}},\ }\href {https://doi.org/10.1103/PhysRevLett.128.170603}
  {\bibfield  {journal} {\bibinfo  {journal} {Phys. Rev. Lett.}\ }\textbf
  {\bibinfo {volume} {128}},\ \bibinfo {pages} {170603} (\bibinfo {year}
  {2022})}\BibitemShut {NoStop}%
\bibitem [{\citenamefont {Kethepalli}\ \emph {et~al.}(2022)\citenamefont
  {Kethepalli}, \citenamefont {Kulkarni}, \citenamefont {Kundu}, \citenamefont
  {Majumdar}, \citenamefont {Mukamel},\ and\ \citenamefont {Schehr}}]{KKK2022}%
  \BibitemOpen
  \bibfield  {author} {\bibinfo {author} {\bibfnamefont {J.}~\bibnamefont
  {Kethepalli}}, \bibinfo {author} {\bibfnamefont {M.}~\bibnamefont
  {Kulkarni}}, \bibinfo {author} {\bibfnamefont {A.}~\bibnamefont {Kundu}},
  \bibinfo {author} {\bibfnamefont {S.~N.}\ \bibnamefont {Majumdar}}, \bibinfo
  {author} {\bibfnamefont {D.}~\bibnamefont {Mukamel}},\ and\ \bibinfo {author}
  {\bibfnamefont {G.}~\bibnamefont {Schehr}},\ }\bibfield  {title} {\bibinfo
  {title} {Edge fluctuations and third-order phase transition in harmonically
  confined long-range systems},\ }\href
  {https://doi.org/10.1088/1742-5468/ac52b2} {\bibfield  {journal} {\bibinfo
  {journal} {J. Stat. Mech.}\ }\textbf {\bibinfo {volume} {2022}},\ \bibinfo
  {pages} {033203} (\bibinfo {year} {2022})}\BibitemShut {NoStop}%
\bibitem [{\citenamefont {Beenakker}(2023)}]{Beenakker2023}%
  \BibitemOpen
  \bibfield  {author} {\bibinfo {author} {\bibfnamefont {C.~W.~J.}\
  \bibnamefont {Beenakker}},\ }\bibfield  {title} {\bibinfo {title} {Pair
  correlation function of the one-dimensional {Riesz} gas},\ }\href
  {https://doi.org/10.1103/PhysRevResearch.5.013152} {\bibfield  {journal}
  {\bibinfo  {journal} {Phys. Rev. Res.}\ }\textbf {\bibinfo {volume} {5}},\
  \bibinfo {pages} {013152} (\bibinfo {year} {2023})}\BibitemShut {NoStop}%
\bibitem [{\citenamefont {Dandekar}\ \emph {et~al.}(2023)\citenamefont
  {Dandekar}, \citenamefont {Krapivsky},\ and\ \citenamefont
  {Mallick}}]{DKM2023}%
  \BibitemOpen
  \bibfield  {author} {\bibinfo {author} {\bibfnamefont {R.}~\bibnamefont
  {Dandekar}}, \bibinfo {author} {\bibfnamefont {P.~L.}\ \bibnamefont
  {Krapivsky}},\ and\ \bibinfo {author} {\bibfnamefont {K.}~\bibnamefont
  {Mallick}},\ }\bibfield  {title} {\bibinfo {title} {Dynamical fluctuations in
  the {Riesz} gas},\ }\href {https://doi.org/10.1103/PhysRevE.107.044129}
  {\bibfield  {journal} {\bibinfo  {journal} {Phys. Rev. E}\ }\textbf {\bibinfo
  {volume} {107}},\ \bibinfo {pages} {044129} (\bibinfo {year}
  {2023})}\BibitemShut {NoStop}%
\bibitem [{\citenamefont {Kethepalli}\ \emph {et~al.}(2024)\citenamefont
  {Kethepalli}, \citenamefont {Kulkarni}, \citenamefont {Kundu}, \citenamefont
  {Majumdar}, \citenamefont {Mukamel},\ and\ \citenamefont {Schehr}}]{KKK204}%
  \BibitemOpen
  \bibfield  {author} {\bibinfo {author} {\bibfnamefont {J.}~\bibnamefont
  {Kethepalli}}, \bibinfo {author} {\bibfnamefont {M.}~\bibnamefont
  {Kulkarni}}, \bibinfo {author} {\bibfnamefont {A.}~\bibnamefont {Kundu}},
  \bibinfo {author} {\bibfnamefont {S.~N.}\ \bibnamefont {Majumdar}}, \bibinfo
  {author} {\bibfnamefont {D.}~\bibnamefont {Mukamel}},\ and\ \bibinfo {author}
  {\bibfnamefont {G.}~\bibnamefont {Schehr}},\ }\bibfield  {title} {\bibinfo
  {title} {Full counting statistics of 1d short range {Riesz} gases in
  confinement},\ }\href {https://doi.org/10.1088/1742-5468/ad66c5} {\bibfield
  {journal} {\bibinfo  {journal} {J. Stat. Mech.}\ }\textbf {\bibinfo {volume}
  {2024}},\ \bibinfo {pages} {083206} (\bibinfo {year} {2024})}\BibitemShut
  {NoStop}%
\bibitem [{\citenamefont {Le~Doussal}\ and\ \citenamefont
  {Schehr}(2025)}]{lpd1}%
  \BibitemOpen
  \bibfield  {author} {\bibinfo {author} {\bibfnamefont {P.}~\bibnamefont
  {Le~Doussal}}\ and\ \bibinfo {author} {\bibfnamefont {G.}~\bibnamefont
  {Schehr}},\ }\bibfield  {title} {\bibinfo {title} {Cumulants and large
  deviations for the linear statistics of the one-dimensional trapped riesz
  gas},\ }\href {https://doi.org/10.1007/s10955-025-03429-6} {\bibfield
  {journal} {\bibinfo  {journal} {J. Stat. Phys.}\ }\textbf {\bibinfo {volume}
  {192}},\ \bibinfo {pages} {47} (\bibinfo {year} {2025})}\BibitemShut
  {NoStop}%
\bibitem [{\citenamefont {Touzo}\ \emph {et~al.}(2025)\citenamefont {Touzo},
  \citenamefont {Le~Doussal},\ and\ \citenamefont {Schehr}}]{lpd2}%
  \BibitemOpen
  \bibfield  {author} {\bibinfo {author} {\bibfnamefont {L.}~\bibnamefont
  {Touzo}}, \bibinfo {author} {\bibfnamefont {P.}~\bibnamefont {Le~Doussal}},\
  and\ \bibinfo {author} {\bibfnamefont {G.}~\bibnamefont {Schehr}},\
  }\bibfield  {title} {\bibinfo {title} {Spatio-temporal fluctuations in the
  passive and active riesz gas on the circle},\ }\href
  {https://doi.org/10.1007/s10955-025-03452-7} {\bibfield  {journal} {\bibinfo
  {journal} {J. Stat. Phys.}\ }\textbf {\bibinfo {volume} {192}},\ \bibinfo
  {pages} {79} (\bibinfo {year} {2025})}\BibitemShut {NoStop}%
\bibitem [{\citenamefont {Kulkarni}\ and\ \citenamefont
  {Sabhapandit}(2026)}]{KS2026RG}%
  \BibitemOpen
  \bibfield  {author} {\bibinfo {author} {\bibfnamefont {M.}~\bibnamefont
  {Kulkarni}}\ and\ \bibinfo {author} {\bibfnamefont {S.}~\bibnamefont
  {Sabhapandit}},\ }\bibfield  {title} {\bibinfo {title} {Nonlinear breathing
  and caustic collapse in quenched long-range interacting gases},\ }\href
  {https://arxiv.org/abs/2611.37516} {\  (\bibinfo {year} {2026})},\ \Eprint
  {https://arxiv.org/abs/2611.37516} {arXiv:2611.37516 [cond-mat.stat-mech]}
  \BibitemShut {NoStop}%
\bibitem [{\citenamefont {Lewin}(2022)}]{Lewin2022}%
  \BibitemOpen
  \bibfield  {author} {\bibinfo {author} {\bibfnamefont {M.}~\bibnamefont
  {Lewin}},\ }\bibfield  {title} {\bibinfo {title} {Coulomb and {Riesz} gases:
  The known and the unknown},\ }\href {https://doi.org/10.1063/5.0086835}
  {\bibfield  {journal} {\bibinfo  {journal} {J. Math. Phys.}\ }\textbf
  {\bibinfo {volume} {63}},\ \bibinfo {pages} {061101} (\bibinfo {year}
  {2022})}\BibitemShut {NoStop}%
\bibitem [{\citenamefont {Hardin}\ \emph {et~al.}(2018)\citenamefont {Hardin},
  \citenamefont {Leblé}, \citenamefont {Saff},\ and\ \citenamefont
  {Serfaty}}]{Hardin2018}%
  \BibitemOpen
  \bibfield  {author} {\bibinfo {author} {\bibfnamefont {D.~P.}\ \bibnamefont
  {Hardin}}, \bibinfo {author} {\bibfnamefont {T.}~\bibnamefont {Leblé}},
  \bibinfo {author} {\bibfnamefont {E.~B.}\ \bibnamefont {Saff}},\ and\
  \bibinfo {author} {\bibfnamefont {S.}~\bibnamefont {Serfaty}},\ }\bibfield
  {title} {\bibinfo {title} {{Large Deviation Principles for Hypersingular
  Riesz Gases}},\ }\href {https://doi.org/10.1007/s00365-018-9431-9} {\bibfield
   {journal} {\bibinfo  {journal} {Constr. Approx.}\ }\textbf {\bibinfo
  {volume} {48}},\ \bibinfo {pages} {61–100} (\bibinfo {year}
  {2018})}\BibitemShut {NoStop}%
\bibitem [{\citenamefont {Leblé}\ and\ \citenamefont
  {Serfaty}(2017)}]{LS2017}%
  \BibitemOpen
  \bibfield  {author} {\bibinfo {author} {\bibfnamefont {T.}~\bibnamefont
  {Leblé}}\ and\ \bibinfo {author} {\bibfnamefont {S.}~\bibnamefont
  {Serfaty}},\ }\bibfield  {title} {\bibinfo {title} {{Large deviation
  principle for empirical fields of Log and Riesz gases}},\ }\href
  {https://doi.org/10.1007/s00222-017-0738-0} {\bibfield  {journal} {\bibinfo
  {journal} {Invent. Math.}\ }\textbf {\bibinfo {volume} {210}},\ \bibinfo
  {pages} {645–757} (\bibinfo {year} {2017})}\BibitemShut {NoStop}%
\bibitem [{\citenamefont {Tailleur}\ and\ \citenamefont
  {Cates}(2009)}]{TC2009}%
  \BibitemOpen
  \bibfield  {author} {\bibinfo {author} {\bibfnamefont {J.}~\bibnamefont
  {Tailleur}}\ and\ \bibinfo {author} {\bibfnamefont {M.~E.}\ \bibnamefont
  {Cates}},\ }\bibfield  {title} {\bibinfo {title} {Sedimentation, trapping,
  and rectification of dilute bacteria},\ }\href
  {https://doi.org/10.1209/0295-5075/86/60002} {\bibfield  {journal} {\bibinfo
  {journal} {Europhys. Lett.}\ }\textbf {\bibinfo {volume} {86}},\ \bibinfo
  {pages} {60002} (\bibinfo {year} {2009})}\BibitemShut {NoStop}%
\bibitem [{\citenamefont {Dhar}\ \emph {et~al.}(2019)\citenamefont {Dhar},
  \citenamefont {Kundu}, \citenamefont {Majumdar}, \citenamefont
  {Sabhapandit},\ and\ \citenamefont {Schehr}}]{DKM2019}%
  \BibitemOpen
  \bibfield  {author} {\bibinfo {author} {\bibfnamefont {A.}~\bibnamefont
  {Dhar}}, \bibinfo {author} {\bibfnamefont {A.}~\bibnamefont {Kundu}},
  \bibinfo {author} {\bibfnamefont {S.~N.}\ \bibnamefont {Majumdar}}, \bibinfo
  {author} {\bibfnamefont {S.}~\bibnamefont {Sabhapandit}},\ and\ \bibinfo
  {author} {\bibfnamefont {G.}~\bibnamefont {Schehr}},\ }\bibfield  {title}
  {\bibinfo {title} {Run-and-tumble particle in one-dimensional confining
  potentials: Steady-state, relaxation, and first-passage properties},\ }\href
  {https://doi.org/10.1103/PhysRevE.99.032132} {\bibfield  {journal} {\bibinfo
  {journal} {Phys. Rev. E}\ }\textbf {\bibinfo {volume} {99}},\ \bibinfo
  {pages} {032132} (\bibinfo {year} {2019})}\BibitemShut {NoStop}%
\bibitem [{\citenamefont {Gu{\'e}neau}\ \emph {et~al.}(2026)\citenamefont
  {Gu{\'e}neau}, \citenamefont {Majumdar},\ and\ \citenamefont
  {Schehr}}]{mlkm-vgbd}%
  \BibitemOpen
  \bibfield  {author} {\bibinfo {author} {\bibfnamefont {M.}~\bibnamefont
  {Gu{\'e}neau}}, \bibinfo {author} {\bibfnamefont {S.~N.}\ \bibnamefont
  {Majumdar}},\ and\ \bibinfo {author} {\bibfnamefont {G.}~\bibnamefont
  {Schehr}},\ }\bibfield  {title} {\bibinfo {title} {Exact stationary state of
  a $d$-dimensional run-and-tumble particle in a harmonic potential},\ }\href
  {https://doi.org/10.1103/mlkm-vgbd} {\bibfield  {journal} {\bibinfo
  {journal} {Phys. Rev. E}\ }\textbf {\bibinfo {volume} {114}},\ \bibinfo
  {pages} {014144} (\bibinfo {year} {2026})}\BibitemShut {NoStop}%
\bibitem [{{\relax DLMF}()}]{NIST:DLMF}%
  \BibitemOpen
  {\relax DLMF},\ \href@noop {} {\bibinfo {title} {{\it NIST Digital Library of
  Mathematical Functions}}},\ \bibinfo {howpublished}
  {\url{https://dlmf.nist.gov/}}\BibitemShut {NoStop}%
\bibitem [{\citenamefont {Wintner}(1938)}]{Wintner1938}%
  \BibitemOpen
  \bibfield  {author} {\bibinfo {author} {\bibfnamefont {A.}~\bibnamefont
  {Wintner}},\ }\href@noop {} {\emph {\bibinfo {title} {Asymptotic
  Distributions and Infinite Convolutions}}}\ (\bibinfo  {publisher} {Edwards
  Brothers},\ \bibinfo {address} {Ann Arbor, MI},\ \bibinfo {year}
  {1938})\BibitemShut {NoStop}%
\bibitem [{\citenamefont {Dharmadhikari}\ and\ \citenamefont
  {Joag-Dev}(1988)}]{Dharmadhikari1988}%
  \BibitemOpen
  \bibfield  {author} {\bibinfo {author} {\bibfnamefont {S.}~\bibnamefont
  {Dharmadhikari}}\ and\ \bibinfo {author} {\bibfnamefont {K.}~\bibnamefont
  {Joag-Dev}},\ }\href@noop {} {\emph {\bibinfo {title} {Unimodality,
  Convexity, and Applications}}},\ Probability and Mathematical Statistics\
  (\bibinfo  {publisher} {Academic Press},\ \bibinfo {address} {Boston},\
  \bibinfo {year} {1988})\BibitemShut {NoStop}%
\bibitem [{\citenamefont {Purkayastha}(1998)}]{Purkayastha1998}%
  \BibitemOpen
  \bibfield  {author} {\bibinfo {author} {\bibfnamefont {S.}~\bibnamefont
  {Purkayastha}},\ }\bibfield  {title} {\bibinfo {title} {Simple proofs of two
  results on convolutions of unimodal distributions},\ }\href
  {https://doi.org/10.1016/S0167-7152(98)00013-3} {\bibfield  {journal}
  {\bibinfo  {journal} {Statist. Probab. Lett.}\ }\textbf {\bibinfo {volume}
  {39}},\ \bibinfo {pages} {97} (\bibinfo {year} {1998})}\BibitemShut {NoStop}%
\bibitem [{\citenamefont {Abramowitz}\ and\ \citenamefont
  {Stegun}(1965)}]{abramowitz1965handbook}%
  \BibitemOpen
  \bibfield  {author} {\bibinfo {author} {\bibfnamefont {M.}~\bibnamefont
  {Abramowitz}}\ and\ \bibinfo {author} {\bibfnamefont {I.~A.}\ \bibnamefont
  {Stegun}},\ }\href@noop {} {\emph {\bibinfo {title} {Handbook of Mathematical
  Functions: With Formulas, Graphs, and Mathematical Tables}}}\ (\bibinfo
  {publisher} {Dover Publications},\ \bibinfo {address} {New York},\ \bibinfo
  {year} {1965})\BibitemShut {NoStop}%
\bibitem [{\citenamefont {Evans}\ \emph {et~al.}(2020)\citenamefont {Evans},
  \citenamefont {Majumdar},\ and\ \citenamefont {Schehr}}]{EMS2020}%
  \BibitemOpen
  \bibfield  {author} {\bibinfo {author} {\bibfnamefont {M.~R.}\ \bibnamefont
  {Evans}}, \bibinfo {author} {\bibfnamefont {S.~N.}\ \bibnamefont
  {Majumdar}},\ and\ \bibinfo {author} {\bibfnamefont {G.}~\bibnamefont
  {Schehr}},\ }\bibfield  {title} {\bibinfo {title} {Stochastic resetting and
  applications},\ }\href {https://doi.org/10.1088/1751-8121/ab7cfe} {\bibfield
  {journal} {\bibinfo  {journal} {J. Phys. A: Math. Theor.}\ }\textbf {\bibinfo
  {volume} {53}},\ \bibinfo {pages} {193001} (\bibinfo {year}
  {2020})}\BibitemShut {NoStop}%
\bibitem [{\citenamefont {Besga}\ \emph {et~al.}(2020)\citenamefont {Besga},
  \citenamefont {Bovon}, \citenamefont {Petrosyan}, \citenamefont {Majumdar},\
  and\ \citenamefont {Ciliberto}}]{Besga2020}%
  \BibitemOpen
  \bibfield  {author} {\bibinfo {author} {\bibfnamefont {B.}~\bibnamefont
  {Besga}}, \bibinfo {author} {\bibfnamefont {A.}~\bibnamefont {Bovon}},
  \bibinfo {author} {\bibfnamefont {A.}~\bibnamefont {Petrosyan}}, \bibinfo
  {author} {\bibfnamefont {S.~N.}\ \bibnamefont {Majumdar}},\ and\ \bibinfo
  {author} {\bibfnamefont {S.}~\bibnamefont {Ciliberto}},\ }\bibfield  {title}
  {\bibinfo {title} {Optimal mean first-passage time for a {B}rownian searcher
  subjected to resetting: Experimental and theoretical results},\ }\href
  {https://doi.org/10.1103/PhysRevResearch.2.032029} {\bibfield  {journal}
  {\bibinfo  {journal} {Phys. Rev. Res.}\ }\textbf {\bibinfo {volume} {2}},\
  \bibinfo {pages} {032029} (\bibinfo {year} {2020})}\BibitemShut {NoStop}%
\bibitem [{\citenamefont {Tal-Friedman}\ \emph {et~al.}(2020)\citenamefont
  {Tal-Friedman}, \citenamefont {Pal}, \citenamefont {Sekhon}, \citenamefont
  {Reuveni},\ and\ \citenamefont {Roichman}}]{talfriedman2020}%
  \BibitemOpen
  \bibfield  {author} {\bibinfo {author} {\bibfnamefont {O.}~\bibnamefont
  {Tal-Friedman}}, \bibinfo {author} {\bibfnamefont {A.}~\bibnamefont {Pal}},
  \bibinfo {author} {\bibfnamefont {A.}~\bibnamefont {Sekhon}}, \bibinfo
  {author} {\bibfnamefont {S.}~\bibnamefont {Reuveni}},\ and\ \bibinfo {author}
  {\bibfnamefont {Y.}~\bibnamefont {Roichman}},\ }\bibfield  {title} {\bibinfo
  {title} {Experimental realization of diffusion with stochastic resetting},\
  }\href {https://doi.org/10.1021/acs.jpclett.0c02122} {\bibfield  {journal}
  {\bibinfo  {journal} {J. Phys. Chem. Lett.}\ }\textbf {\bibinfo {volume}
  {11}},\ \bibinfo {pages} {7350} (\bibinfo {year} {2020})}\BibitemShut
  {NoStop}%
\bibitem [{\citenamefont {Chafa{\"\i}}\ \emph {et~al.}(2022)\citenamefont
  {Chafa{\"\i}}, \citenamefont {Saff},\ and\ \citenamefont
  {Womersley}}]{CHAFAI2022126367}%
  \BibitemOpen
  \bibfield  {author} {\bibinfo {author} {\bibfnamefont {D.}~\bibnamefont
  {Chafa{\"\i}}}, \bibinfo {author} {\bibfnamefont {E.~B.}\ \bibnamefont
  {Saff}},\ and\ \bibinfo {author} {\bibfnamefont {R.~S.}\ \bibnamefont
  {Womersley}},\ }\bibfield  {title} {\bibinfo {title} {On the solution of a
  riesz equilibrium problem and integral identities for special functions},\
  }\href {https://doi.org/https://doi.org/10.1016/j.jmaa.2022.126367}
  {\bibfield  {journal} {\bibinfo  {journal} {J. Math. Anal. Appl.}\ }\textbf
  {\bibinfo {volume} {515}},\ \bibinfo {pages} {126367} (\bibinfo {year}
  {2022})}\BibitemShut {NoStop}%
\bibitem [{\citenamefont {Byun}\ \emph {et~al.}(2026)\citenamefont {Byun},
  \citenamefont {Forrester}, \citenamefont {Majumdar},\ and\ \citenamefont
  {Schehr}}]{BYUN2026130813}%
  \BibitemOpen
  \bibfield  {author} {\bibinfo {author} {\bibfnamefont {S.-S.}\ \bibnamefont
  {Byun}}, \bibinfo {author} {\bibfnamefont {P.~J.}\ \bibnamefont {Forrester}},
  \bibinfo {author} {\bibfnamefont {S.~N.}\ \bibnamefont {Majumdar}},\ and\
  \bibinfo {author} {\bibfnamefont {G.}~\bibnamefont {Schehr}},\ }\bibfield
  {title} {\bibinfo {title} {Equilibrium measures for higher dimensional
  rotationally symmetric riesz gases},\ }\href
  {https://doi.org/https://doi.org/10.1016/j.jmaa.2026.130813} {\bibfield
  {journal} {\bibinfo  {journal} {J. Math. Anal. Appl.}\ }\textbf {\bibinfo
  {volume} {563}},\ \bibinfo {pages} {130813} (\bibinfo {year}
  {2026})}\BibitemShut {NoStop}%
\bibitem [{\citenamefont {Turchette}\ \emph {et~al.}(2000)\citenamefont
  {Turchette}, \citenamefont {Kielpinski}, \citenamefont {King}, \citenamefont
  {Leibfried}, \citenamefont {Meekhof}, \citenamefont {Myatt}, \citenamefont
  {Rowe}, \citenamefont {Sackett}, \citenamefont {Wood}, \citenamefont {Itano},
  \citenamefont {Monroe},\ and\ \citenamefont {Wineland}}]{turchette2000}%
  \BibitemOpen
  \bibfield  {author} {\bibinfo {author} {\bibfnamefont {Q.~A.}\ \bibnamefont
  {Turchette}}, \bibinfo {author} {\bibfnamefont {D.}~\bibnamefont
  {Kielpinski}}, \bibinfo {author} {\bibfnamefont {B.~E.}\ \bibnamefont
  {King}}, \bibinfo {author} {\bibfnamefont {D.}~\bibnamefont {Leibfried}},
  \bibinfo {author} {\bibfnamefont {D.~M.}\ \bibnamefont {Meekhof}}, \bibinfo
  {author} {\bibfnamefont {C.~J.}\ \bibnamefont {Myatt}}, \bibinfo {author}
  {\bibfnamefont {M.~A.}\ \bibnamefont {Rowe}}, \bibinfo {author}
  {\bibfnamefont {C.~A.}\ \bibnamefont {Sackett}}, \bibinfo {author}
  {\bibfnamefont {C.~S.}\ \bibnamefont {Wood}}, \bibinfo {author}
  {\bibfnamefont {W.~M.}\ \bibnamefont {Itano}}, \bibinfo {author}
  {\bibfnamefont {C.}~\bibnamefont {Monroe}},\ and\ \bibinfo {author}
  {\bibfnamefont {D.~J.}\ \bibnamefont {Wineland}},\ }\bibfield  {title}
  {\bibinfo {title} {Heating of trapped ions from the quantum ground state},\
  }\href {https://doi.org/10.1103/PhysRevA.61.063418} {\bibfield  {journal}
  {\bibinfo  {journal} {Phys. Rev. A}\ }\textbf {\bibinfo {volume} {61}},\
  \bibinfo {pages} {063418} (\bibinfo {year} {2000})}\BibitemShut {NoStop}%
\bibitem [{\citenamefont {Brownnutt}\ \emph {et~al.}(2015)\citenamefont
  {Brownnutt}, \citenamefont {Kumph}, \citenamefont {Rabl},\ and\ \citenamefont
  {Blatt}}]{Brownnutt2015}%
  \BibitemOpen
  \bibfield  {author} {\bibinfo {author} {\bibfnamefont {M.}~\bibnamefont
  {Brownnutt}}, \bibinfo {author} {\bibfnamefont {M.}~\bibnamefont {Kumph}},
  \bibinfo {author} {\bibfnamefont {P.}~\bibnamefont {Rabl}},\ and\ \bibinfo
  {author} {\bibfnamefont {R.}~\bibnamefont {Blatt}},\ }\bibfield  {title}
  {\bibinfo {title} {Ion-trap measurements of electric-field noise near
  surfaces},\ }\href {https://doi.org/10.1103/RevModPhys.87.1419} {\bibfield
  {journal} {\bibinfo  {journal} {Rev. Mod. Phys.}\ }\textbf {\bibinfo {volume}
  {87}},\ \bibinfo {pages} {1419} (\bibinfo {year} {2015})}\BibitemShut
  {NoStop}%
\bibitem [{\citenamefont {Dobson}(1994)}]{Dobson1994}%
  \BibitemOpen
  \bibfield  {author} {\bibinfo {author} {\bibfnamefont {J.~F.}\ \bibnamefont
  {Dobson}},\ }\bibfield  {title} {\bibinfo {title} {Harmonic-potential
  theorem: Implications for approximate many-body theories},\ }\href
  {https://doi.org/10.1103/PhysRevLett.73.2244} {\bibfield  {journal} {\bibinfo
   {journal} {Phys. Rev. Lett.}\ }\textbf {\bibinfo {volume} {73}},\ \bibinfo
  {pages} {2244} (\bibinfo {year} {1994})}\BibitemShut {NoStop}%
\end{thebibliography}%

\end{document}